\documentclass[sigconf]{acmart} 
\AtBeginDocument{%
  }

\newcommand{\OurParagraph}[1]{\vspace*{0.8mm}\noindent\textbf{#1}}

\usepackage{multirow}
\usepackage{subcaption}
\usepackage{enumitem}
\usepackage{pifont}   % for \ding{182} etc. in figure captions
\copyrightyear{2027}
\acmYear{2027}
\setcopyright{cc}
\setcctype{by}
\acmConference[IUI '27]{32nd International Conference on Intelligent User Interfaces}{February 08--11, 2027}{Helsinki, Finland}
\acmBooktitle{32nd International Conference on Intelligent User Interfaces (IUI '27), February 08--11, 2027, Helsinki, Finland}
\acmDOI{10.1145/3817122.3872778}
\acmISBN{979-8-4007-2765-8/2027/02}

\begin{document}

\title[Is it Explanation or Control?]{Is it Explanation or Control? An Experimental Study of Counterfactual Explanations and User Control in News Recommender Systems}


%%%%% WE SHOULD CHECK THIS AND HOW WE DO AFFILIATIONS %%%
\author{Fehmican Aydemir}
\authornote{Both authors contributed equally to this research.}
\email{f.aydemir@student.tue.nl}
\affiliation{%
  \institution{Jheronimus Academy of Data Science}
  \city{'s-Hertogenbosch}
  \country{The Netherlands}
}
\affiliation{%
  \institution{Eindhoven University of Technology}
  \city{Eindhoven}
  \country{The Netherlands}
}

\author{Jasmin Kareem}
\authornotemark[1]
%\correspondingauthor
\email{j.kareem@tue.nl}

\affiliation{%
  \institution{Jheronimus Academy of Data Science}
  \city{'s-Hertogenbosch}
  \country{The Netherlands}
}
\affiliation{%
  \institution{Eindhoven University of Technology}
  \city{Eindhoven}
  \country{The Netherlands}
}
\affiliation{%
  \institution{University of Amsterdam}
  \city{Amsterdam}
  \country{The Netherlands}
}

\author{Martijn C. Willemsen}
\email{m.c.willemsen@tue.nl}
\affiliation{%
  \institution{Jheronimus Academy of Data Science}
  \city{'s-Hertogenbosch}
  \country{The Netherlands}
}
\affiliation{%
  \institution{Eindhoven University of Technology}
  \city{Eindhoven}
  \country{The Netherlands}
}

\renewcommand{\shortauthors}{Aydemir et al.}

\begin{abstract}
  Personalized news recommender systems shape what information users encounter online, yet they often operate according to criteria that users cannot easily understand or control. Whilst there has been prior work investigating transparency and control mechanisms in recommender systems, it remains unclear which of these two components actually drives better user outcomes, and whether counterfactual explanations in particular help with user agency. We investigate this through \textit{NewsFlow}, a custom news recommender system user interface, supporting counterfactual explanations and user reading-history control. We vary the explanation and control features in a $2 \times 2$ between-subjects design to evaluate their individual and joint effects on user satisfaction and engagement. We report results from a pilot study (N=70) that informed our design, followed by a main study (N=258) on Prolific. Combining self-report survey measures with behavioral interaction data, we further model the relationships between perceived transparency, agency, personalization, trust, and satisfaction. Our findings offer converging evidence, across a pilot and a main study, for the role of counterfactual explanations and control in shaping user trust and transparency. We found that explanations increased users' sense of agency, which in turn drove perceived transparency, and transparency positively predicted both trust and satisfaction. Yet, control showed the opposite pattern, reducing rather than enhancing transparency. Combining explanations with control further reduced satisfaction in the main study, but not in the pilot study, possibly due to recommendation quality. Overall, these results suggest that explanations, more than control, should be prioritized to build trust in news recommender systems. These results inform and motivate future work to investigate the role of recommendation quality and longer-term user behavior in explanation and control mechanisms.
\end{abstract}




\maketitle

\section{Introduction}
\label{section:introduction}
Personalized news recommender systems learn from historical user interactions to rank the news articles a reader is most likely to engage with. They have become an increasingly important tool through which people encounter news online ~\cite{Wu2023Personalized,Bauer2024Where}. Yet, while these systems make consequential choices about what information citizens see, they typically operate according to criteria that users can neither understand nor influence~\cite{mitova2024exploring,Harambam2019Designing}. This opacity carries consequences for informed citizenship and public debate, such as reduced user autonomy and weak accountability ~\cite{helberger2021democratic}. Moreover, legal frameworks such as the Digital Services Act~\cite{leerssen2024outside,helbergerregulation}, and the broader European AI governance debates, will likely require providers of recommender systems to give users more control over their data and be transparent about how their recommendations were created.

Whilst there is a clear need and regulatory push for transparency and control in this domain, it remains unclear to what extent explanation and control features actually help users engage more deliberately with algorithmic news recommender systems. Prior work in the news domain has largely investigated simple \textit{"why this"} explanations~\cite{ter2017news, Storms2022Transparency, Harambam2019Designing}, where explainability is limited to news categories such as \textit{"because you like sports"}. These explanations can raise reported trust and satisfaction~\cite{tintarev2015explaining}, but they are neither particularly actionable nor especially informative about how the system works. Counterfactual explanations, by contrast, are contrastive: they show what would need to change in the user's history or profile for the recommendation to change. Prior work suggests this format is often more intuitive than other explanation types~\cite{wachter2017counterfactual,miller2019explanation}. Even so, the empirical picture is mixed. \citet{Upadhyay2025Counterfactual} showed that counterfactual explanations did not improve user outcomes in a college internship re-application task. In the news domain, various work suggests that there is a gap between what users say they want and what they actually use; participants say they want explanations but rarely use them in practice \cite{ter2017news,egbert2026toexplain}. Some work suggests that transparency alone is insufficient or too overwhelming for users~\cite{kizilcec2016much}, and its usefulness may depend on whether users also have a means to act on what they see~\cite{Storms2022Transparency, Harambam2019Designing}.

The few studies that manipulate explanation and control together suggest the interaction effects between the two are not so straightforward. \citet{tsai2019explaining, tsai2021effects} report that combining them yields the best overall user experience, but the two mechanisms have opposing effects on individual constructs such as perceived controllability and recommendation quality. Qualitative work in the news domain has argued more broadly that transparency and control are conceptually intertwined, with each incomplete without the other~\cite{Storms2022Transparency, Harambam2019Designing}. Counterfactual explanations are especially relevant in this respect. A statement such as \textit{"if you removed this article from your reading history, this recommendation would disappear"} identifies the specific user input that shaped the output and shows how changing that input would alter the system’s behavior. 

This raises the question at the heart of this work: does the value of counterfactual explanations rest on the explanations themselves, or on their pairing with a concrete control mechanism such as the ability to edit one's reading history? Disentangling the two matters theoretically and practically. Theoretically, it speaks to competing accounts of why transparency helps at all: \citet{kulesza2013too} argue that understanding is intrinsically valuable because it improves users' mental models of the system, while others hold that transparency and control are mutually dependent, with each incomplete without the other~\cite{jannach2019explanationsbook, Storms2022Transparency}. Practically, the distinction has direct implications for system design. If explanations alone drive user outcomes, then providers gain little from the additional engineering cost of exposing control mechanisms. If the effect is joint, then the two features need to be designed and evaluated together.

In this work, we address this gap through a $2 \times 2$ between-subjects experiment in which participants interact with \textit{NewsFlow}, a custom-built personalized news recommender system\footnote{Supplementary material at \url{https://github.com/fehmicanaydemir/newsflow-explanation-or-control}}. Participants are randomly assigned to one of four conditions with or without counterfactual explanations and with or without a reading-history control feature, and complete a short task designed to simulate normal reading behaviour. We collect both survey responses based on established recommender-system evaluation instruments~\cite{knijnenburg2012explaining} to measure user perceptions and experiences and interaction data, letting us check whether users' self-reports match their actual engagement with the explanation and control features. 

In summary, we make the following contributions:
\begin{itemize}
\item \textit{NewsFlow}, an interactive news recommender that integrates counterfactual explanations and reading-history control as independently manipulable features.
\item A pilot study with 70 participants that refined the study design, and a follow-up study with 258 participants recruited via Prolific.
\item A structural equation model (SEM) linking perceived agency, transparency, personalization, trust, and satisfaction.
\item Empirical evidence on how counterfactual explanations and reading-history control, independently and jointly, shape user satisfaction and engagement in a news recommendation setting.
\item Results showing that counterfactual explanations, more than control, shape perceived agency and transparency, which subsequently affects trust and satisfaction. However, differences between the pilot and main study show that recommendation quality is an important driving factor for explanation satisfaction.
\end{itemize}

The rest of the paper is organized as follows. Section~\ref{section:relatedwork} reviews related work. Section~\ref{section:ResearchQuestions} details the overall study design, theoretical framework and research questions. The study details and results of the pilot and main study, including the user interface design, are described in Sections~\ref{section:pilot} and \ref{section:main}, accordingly. Lastly, Section~\ref{section:conclusion} discusses the implications of our findings and the limitations of this study.

\section{Related Work}
\label{section:relatedwork}
In this section, we discuss related work to explainability and user control in recommender systems, as well as the intersection between these areas of research.

\subsection{Explainability in Recommender Systems}
% All about prior work testing explanations in recommender systems 
% history of explainability in recommender systems
There is a substantial body of research on explanations in recommender systems from a user perspective~\cite{Herlocker2000, tintarev2015explaining}, historically treating explanation less as a matter of exposing the underlying model's mechanisms and more as a matter of shaping the user's experience. More recently, algorithmic approaches to generating recommendation explanations have advanced considerably \cite{Zhang2020Explainable}, accompanied by growing attention to how such explanations should be evaluated \cite{piscopo2023report, Inel2023QUARE}, as reflected in a recent survey of user studies evaluating recommender system explanations \cite{Wardatzky2025whom}.

% post hoc and counterfactual explanations
Much of this progress builds on post-hoc, local explanation methods from the broader explainable AI community, particularly LIME \cite{ribeiro2016should} and SHAP \cite{lundberg2017unified}, which have since been adapted to collaborative filtering settings \cite{nobrega2019towards, zhong2022shap}. Counterfactual explanations similarly originated as a general framework for algorithmic decision-making \cite{wachter2017counterfactual} before being adapted to recommender systems \cite{tran2021counterfactual, barkan2024counterfactual, baklanov2024ceers}. Because recommender systems are built on historical user interactions, counterfactual reasoning maps naturally onto the task of explaining why a particular recommendation was made and what user behavior would have led to a different outcome. Moreover, counterfactual explanations are contrastive by nature, which \citet{miller2019explanation} argues aligns with how humans naturally explain events to one another. However, \citet{Upadhyay2025Counterfactual} show that counterfactual explanations do not necessarily lead to better user outcomes, highlighting the need to study their effects empirically in specific domains.

% LLM explanations 
Another line of work uses Large Language Models (LLMs) to generate text-based explanations for recommendations \cite{said2025explaining}, though such explanations arguably function more as justifications than as analytical explanations. \citet{lubos2024llm} find that LLM-generated explanations are appreciated by users and can support various explanation goals, while \citet{silva2024leveraging} show that personalizing LLM explanations does not necessarily improve perceived personalization over generic ones.

% Intrinsic Interpretability
A separate line of work pursues intrinsic interpretability, designing architectures whose internal structure is itself transparent. Examples include shallow neural architectures amenable to layer-wise relevance propagation \cite{fusco2019reconet}, knowledge graph reasoning paths \cite{Tai2021UserCentric, gao2019explainable, Jiang2023RCENR}. In the news domain specifically, prior work has explored topic modelling \cite{Liu2024Topic}, integrated gradients over reading histories \cite{explainingMoller2025}, and sparse autoencoders for interpreting article embeddings and supporting editorial teams \cite{spisak2025segment}.

% User studies on explanations in recommender systems
User preferences for explanations are, however, highly context-dependent and shaped by stakeholder role and expertise \cite{szymanski2025disentangling}. In low-stakes entertainment domains, users tend to prefer simple, positive explanations \citep{tran2023user, ahmad2025tell}, which suggests that higher-stakes domains may call for more complex explanation strategies. Yet, explanations do not always benefit users, with \citet{Tran2021Do} finding that users primarily want explanations when dissatisfied with recommendations, and that explanation goals are interdependent. In the news domain specifically, \citet{ter2017news} found that users report wanting explanations yet rarely engage with them in practice. Similarly, \citet{egbert2026toexplain} found in a two-study design with \textit{DER SPIEGEL} subscribers that transparency increased satisfaction and trust while technical transparency did not, and that in a large-scale field experiment only a small subset of users engaged with transparency features, but those who did showed markedly higher engagement with recommendations. While \citet{forstner2026explanations} show that needs-based textual explanations alone were not sufficient to overcome established topic preferences, though explanations with higher perceived salience were associated with greater likelihood of article selection. These findings echo a broader pattern identified by \citet{kizilcec2016much}, who show that being either too transparent or not transparent enough can erode user trust in algorithmic systems. Relatedly, \citet{Buccinca2025Contrastive} demonstrate that contrastive explanations significantly enhance users' independent decision-making compared to unilateral explanations, without sacrificing accuracy. \citet{kulesza2013too} offer one account of why this might be the case, finding that explanations are intrinsically valuable insofar as they help users build more accurate mental models of the system.

% How our work is different
Our work contributes to this line of research by evaluating personalized counterfactual explanations in the news recommendation domain through a large-scale experiment with users. To the best of our knowledge, this is the first study to examine computed counterfactual explanations in this context. 

\subsection{User Control and Agency}
% This should be about papers related to control-ability in recommendation. Also including user evaluation of control
%early work in user control recommender systems
Early work on user control mechanisms in recommender systems focused on letting users tune preferences, inspect the underlying profile, or switch between algorithms, with mixed evidence on whether more control consistently helps~\cite{hijikata2012relation,harper2015putting,knijnenburg2012inspectability,jameson2002pros,bakalov2013approach}. These earlier perspectives on user control were further taxonomized by \citet{jannach2016user}, whose survey of Amazon users found that available control features were rarely used in practice. Reasons including the perceived low quality of the recommendations themselves, the unclear consequences of feedback and control actions, and the added effort they required. There is also early work on user control in news recommender systems showing that while users welcome the ability to steer their recommendations along dimensions like time, location, and interest, they can also feel overburdened when given too many configuration choices~\cite{ingvaldsen2015user,su2016interactive}. 

% recent work in user control in news recommender systems
More recently, \citet{jin2020effects} showcased that for music recommender systems, a users' musical sophistication determined how much they benefited from interactive controls and visualizations. \citet{Liang2021} showed that mood control over music recommendations was effective only for the more complex visualization type that allowed users to understand the mechanism behind the control and recommendations. In the news domain, user controls have also had recent interest. For instance, \citet{kunkel2020newsviz} showed that an interactive treemap visualization of a user's preference profile increased perceived control over a news recommender relative to a slider-based interface, with the same levels of transparency and satisfaction. Industry collaborations at \textit{DER SPIEGEL} have identified user control, along with diversity and beyond-accuracy metrics such as novelty and serendipity, as key directions for the further development of responsible news recommender systems~\cite{bridging2026egbert}. Beyond explicit control panels, researchers have also studied lighter-touch mechanisms such as diversity nudges~\cite{modre2023value} and lightweight like/dislike feedback~\cite{Heitz2026Informfully}.

However, control mechanisms are not always seen positively by users. \citet{moeller2023outofcontrol} showed in a news recommender study that while genuine control mechanisms raised users' perceived control, they did not necessarily improve satisfaction and result in higher levels of engagement with control panels. This highlights the importance of how control mechanisms are designed and communicated to end users, as well as warranting further investigation into why users choose not to engage with control features. In a similar vein, \citet{rezk2024agency} found that users value the option of agency in personalized news, but often decline to use it. This stems not from a disinterest, but from a mix of trust in the system, reluctance to take on responsibility, and a broader conception of agency that extends beyond the interface itself. Importantly, they framed transparency as a prerequisite for meaningful agency, and specifically wanted causal, why-based explanations rather than mere visibility into system decisions.

This prior work motivates our own investigation of whether pairing control mechanisms with counterfactual explanations helps users act on their preferences more confidently. We are particularly interested in a reading-history control feature, where users are able to remove previously read news articles, as this pairs well with counterfactual explanations. Additionally, we contribute to research aiming to form a better understanding of why there are both positive and negative attitudes towards user agency.

\subsection{The Explanation–Control Relationship}
Explanations and user control are often described together as complementary mechanisms for making recommender systems more transparent and user-centric~\cite{jannach2019explanationsbook}. In practice, however, the two are neither independent nor consistently mutually reinforcing, and how they combine seems to depend on both the design of the interface and the type of end-user.

Direct empirical evidence on how explanations and control interact is limited. In one of the more thorough factorial investigations, \citet{tsai2019explaining} added several types of explanations to an interactive hybrid social recommender and found that explanations significantly improved perceived explainability but at the same time reduced perceived controllability. In a follow-up, \citet{tsai2021effects} crossed controllability and explainability in a $2 \times 2$ within-subjects design and found that the full condition, with both mechanisms enabled, produced the best subjective user experience, and that both features contributed to perceived transparency, though explanations had the stronger effect. Yet explanations also negatively affected perceived recommendation quality while control had a positive effect, again suggesting that the two mechanisms have more complex effects.

In the music domain, \citet{millecamp2019explain} found that the benefits of explanations depend on need for cognition: users low in need for cognition benefited most, while users high in need for cognition sometimes lost confidence when exposed to detailed explanations. Design decisions beyond the presence of a mechanism also matter, as \citet{schnabel2020impact} showed on a like-based feedback interface, where increasing the immediacy and visibility of feedback consequences raised perceived transparency and made users more selective in their interactions. More recent design work argues explicitly for integration rather than separation of the two mechanisms. \citet{wu2026rethinking} developed a provocative prototype for general AI-driven recommenders that combined data-use management, content discovery, and context-based recommendation modes, and reported that surfacing back-end effects at the front-end interface, rather than layering transparency and control as separate features, was central to users' sense of agency and trust.

Work explicitly in the news domain is comparatively sparse but points in a similar direction. \citet{Harambam2019Designing}, working with Dutch news readers in focus groups, found that user control was most valued when paired with an intelligible user profile that surfaced users' reading history and preferences. \citet{Storms2022Transparency} reached a similar conclusion through co-design workshops on a news recommender, reporting that transparency without control left users frustrated, while control without transparency left them unsure what their actions were doing. \citet{mitova2024exploring} report a similar pattern at population scale in a five-nation survey of news users, finding that people across national contexts want both transparency and control in news recommenders, and that the desire for control is consistently stronger than the desire for transparency.

Despite this body of work, studies of explanation and control in news recommendation have often used surveys and focus groups, revealing a need for more realistic interaction evaluations of what these interventions actually do to user behaviour \cite{tintarev2024measuring}. Moreover, there is little empirical evidence for counterfactual explanations in recommender systems. Our study responds to this by combining a custom-built news recommender running on news content with functioning counterfactual explanations in a $2 \times 2$ between-subjects study design.

\section{Research Question \& Study Framework}
\label{section:ResearchQuestions}
% Potential sub-sections to structure the text
Building on the literature reviewed in Section~\ref{section:relatedwork}, our study asks: 

\begin{itemize}
    \item \textbf{RQ1:} \textit{Do counterfactual explanations and reading history control in a personalized news recommender system improve user trust and satisfaction?} 
    \item \textbf{RQ2:} \textit{Does the combination of both features produce stronger effects than either feature alone?}
\end{itemize}

 We address this through four families of hypotheses. The first concerns main effects on our mediating perceptual constructs, perceived agency, transparency, and personalization (H1--H2), which are described in Section~\ref{sec:h1_h2}. In Section~\ref{sec:h3_h4}, we define the direct effects of each manipulated feature on user satisfaction and trust (H3--H4). Section~\ref{sec:h5} concerns the combined effects of explanation and control (H5) and the final hypothesis presented in Section~\ref{sec:h6} concerns the effects of perceptions on satisfaction and the mediations via perceptions (H6). H1--H4 and H6 address RQ1, whereas H5 addresses RQ2.

\begin{figure*}[h!]
    \centering
    \includegraphics[width=\linewidth]{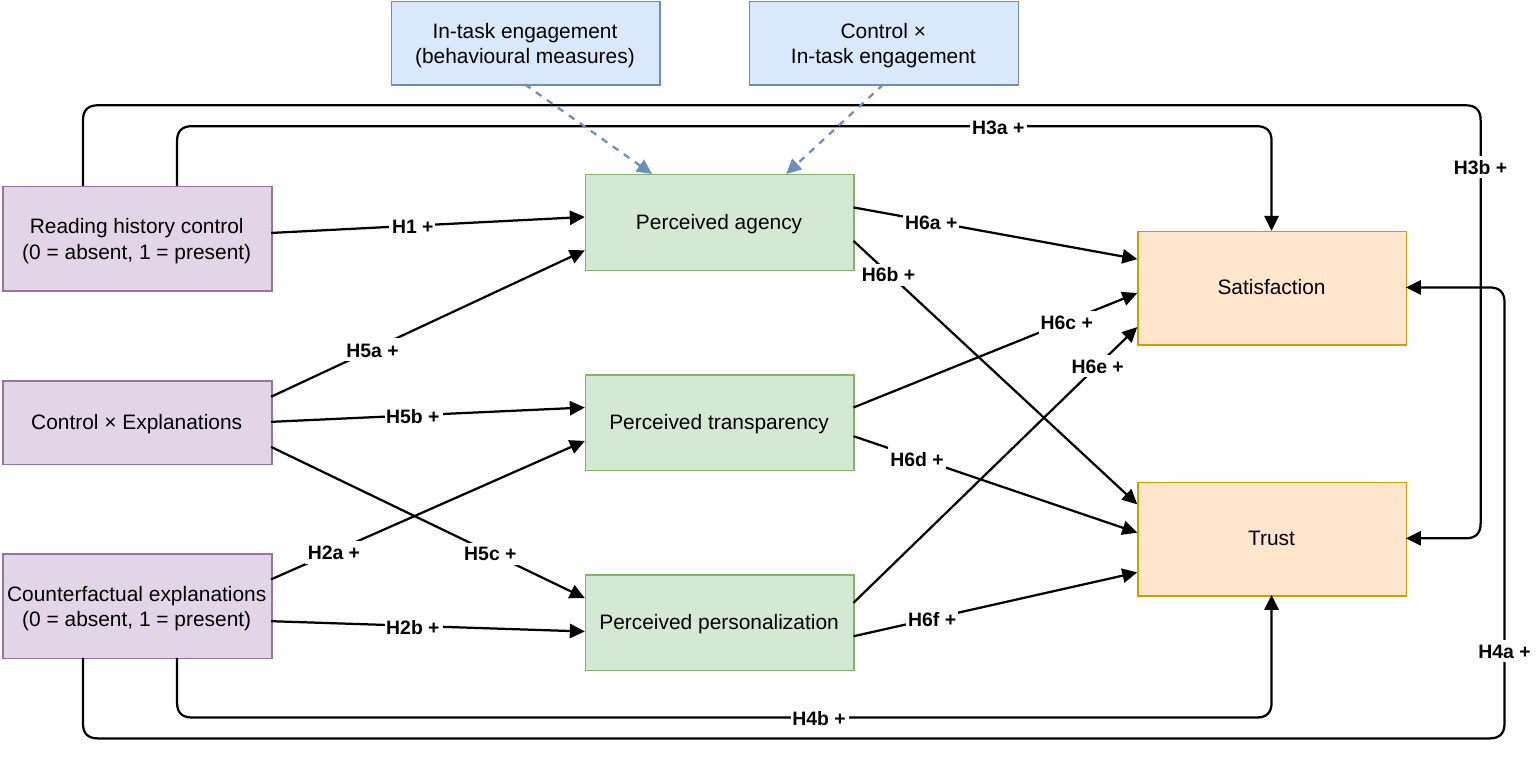}
    \caption{Conceptual model of the hypothesized effects of counterfactual explanations and reading history control on trust and satisfaction through perceived transparency, perceived agency, and perceived personalization. Each solid arrow represents a hypothesized effect in the direction of the arrow; its bold label gives the hypothesis number, and "+" indicates an expected positive effect. Boxes marked "$\times$" represent interaction terms. Dashed arrows indicate covariate effects that were not hypothesized. Boxes are color-coded by category: purple indicates objective system aspects (the experimental conditions and their interaction), green indicates subjective system aspects (mediators), orange indicates user experience outcomes, and blue indicates the in-task engagement covariate and its interactions.}
    \Description{Path diagram with four columns. The left column has three purple boxes: reading history control (0 = absent, 1 = present), the interaction of control and explanations, and counterfactual explanations (0 = absent, 1 = present). The center column has three green boxes for perceived agency, perceived transparency, and perceived personalization. The right column has two orange boxes, satisfaction and trust. Two blue boxes above the center column, in-task engagement and control by in-task engagement, send dashed arrows to perceived agency. Control predicts agency (H1). Explanations predict transparency (H2a) and personalization (H2b). The control by explanations interaction predicts agency (H5a), transparency (H5b), and personalization (H5c). Agency predicts satisfaction (H6a) and trust (H6b). Transparency predicts satisfaction (H6c) and trust (H6d). Personalization predicts satisfaction (H6e) and trust (H6f). Control has direct paths to satisfaction (H3a) and trust (H3b), and explanations have direct paths to satisfaction (H4a) and trust (H4b). Every hypothesized effect is labeled as positive.}
    \label{figure:conceptualmodel}
\end{figure*}

To test these hypotheses, we use a $2\times 2$ between-subjects design in which counterfactual explanations and reading-history control are each either present or absent in the interface. Figure~\ref{figure:conceptualmodel} shows the corresponding theoretical SEM, which links the two manipulated features to satisfaction and trust through perceived agency, transparency, and personalization. By modelling how counterfactual explanations and reading-history control shape subjective user perceptions and, through them, satisfaction and trust, this framework offers a suitable structure for our study.

\subsection{Main Effects on user Perceptions}
\label{sec:h1_h2}

\paragraph{Reading history control and perceived agency.}
Prior work in news recommendation suggests that giving users direct means to shape their recommendations increases their perceived agency over the system~\cite{Harambam2019Designing, moeller2023outofcontrol}. \citet{rezk2024agency} found that participants explicitly framed the ability to override system decisions as an expression of agency, though many chose not to exercise it. We therefore expect NewsFlow's reading-history control feature to raise perceived agency, whether or not participants actively use it.

\begin{enumerate}[label=\textbf{H1:}, leftmargin=16mm]
    \item Reading history control will increase perceived agency compared to no control.
\end{enumerate}

\paragraph{Counterfactual explanations, transparency, and personalization.}
Counterfactual explanations describe the causal link between a user's inputs and the system's outputs~\cite{wachter2017counterfactual, miller2019explanation}, which should raise perceived transparency~\cite{tsai2019explaining, tsai2021effects}. They should also make the personalization process more salient by showing which specific reading-history items shaped the recommendation~\cite{tintarev2015explaining, ter2017news}.

\begin{enumerate}[leftmargin=16mm]
    \item[\textbf{H2a\&b:}] Counterfactual explanations will increase perceived transparency (\textbf{H2a}) and perceived personalization (\textbf{H2b}) compared to no explanations.
\end{enumerate}

\subsection{Direct Effects on Satisfaction and Trust}
\label{sec:h3_h4}

\paragraph{Reading history control on satisfaction and trust.}
Control features are consistently associated with higher user satisfaction and trust in recommender systems~\cite{Harambam2019Designing, jannach2019explanationsbook}, and qualitative work in the news domain suggests that being able to act on the system's outputs is central to trusting them~\cite{Storms2022Transparency}.

\begin{enumerate}[leftmargin=16mm]
    \item[\textbf{H3a\&b:}] Reading history control will increase satisfaction (\textbf{H3a}) and trust (\textbf{H3b}) compared to no control.
\end{enumerate}

\paragraph{Counterfactual explanations on satisfaction and trust.}
Explanations of recommender-system outputs raise reported satisfaction~\cite{tsai2021effects}, and they are argued to build trust by giving users a more accurate mental model of the system~\cite{kulesza2013too}.

\begin{enumerate}[leftmargin=16mm]
    \item[\textbf{H4a\&b:}] Counterfactual explanations will increase satisfaction (\textbf{H4a}) and trust (\textbf{H4b}) compared to no explanations.
\end{enumerate}

\subsection{Interaction Effects on Perceptions}
\label{sec:h5}
The literature offers competing predictions about how explanations and control combine. \citet{tsai2019explaining} found that explanations reduced perceived controllability, while \citet{tsai2021effects} reported an overall additive benefit of combining both features, but with the two mechanisms sometimes acting in opposite directions on individual constructs. Qualitative and design-oriented work has argued more consistently that transparency and control are mutually reinforcing: transparency without control leaves users frustrated, while control without transparency leaves users unsure of the consequences of their actions~\cite{Storms2022Transparency, Harambam2019Designing}. We follow the latter view and predict that each feature amplifies the other's effect on the corresponding mediator, though we note that the empirical evidence for this pattern is limited and that H5 constitutes a genuine test rather than a replication.

\begin{enumerate}[leftmargin=11mm]
    \item[\textbf{H5a:}] Counterfactual explanations will moderate the effect of reading history control on perceived agency, such that the effect of control on perceived agency is stronger when explanations are present.
    \item[\textbf{H5b:}] Reading history control will moderate the effect of counterfactual explanations on perceived transparency, such that the effect of explanations on perceived transparency is stronger when reading history control is present.
    \item[\textbf{H5c:}] Reading history control will moderate the effect of counterfactual explanations on perceived personalization, such that the effect of explanations on perceived personalization is stronger when reading history control is present.
\end{enumerate}

\subsection{Effects of Perceptions on Experiences}
\label{sec:h6}
Following the framework of \citet{knijnenburg2012explaining}, we expect experiences (Satisfaction and Trust) to be affected by user perceptions (agency, transparency and personalization).

\begin{enumerate}[leftmargin=16mm]
    \item[\textbf{H6a\&b:}] The effect of reading history control on satisfaction (\textbf{H6a}) and trust (\textbf{H6b}) will be mediated by perceived agency.
    \item[\textbf{H6c\&d:}] The effect of counterfactual explanations on satisfaction (\textbf{H6c}) and trust (\textbf{H6d}) will be mediated by perceived transparency.
     \item[\textbf{H6e\&f:}] The effect of counterfactual explanations on satisfaction (\textbf{H6e}) and trust (\textbf{H6f}) will be mediated by perceived personalization.
   \end{enumerate}
\subsection{Mediation by Perceptions}
Following the framework of \citet{knijnenburg2012explaining}, we treat objective system features (explanations, control) as acting on outcomes (satisfaction, trust) partly indirectly, through users' subjective perceptions (agency, transparency, personalization). In other words, beyond the direct effects of control and explanation on satisfaction and trust (H3-H5) we expect the perceptions (agency, transparency and personalization) to mediate the (indirect) effects of control and explanations (and their interaction on satisfaction and trust). We will not label all individual pathways but will test and discuss all relevant indirect effects in the results section.

% Figure: Pilot study interface and study procedure
\begin{figure*}[t!]
\centering
\begin{subfigure}[b]{\linewidth}
    \centering
    \includegraphics[width=\linewidth]{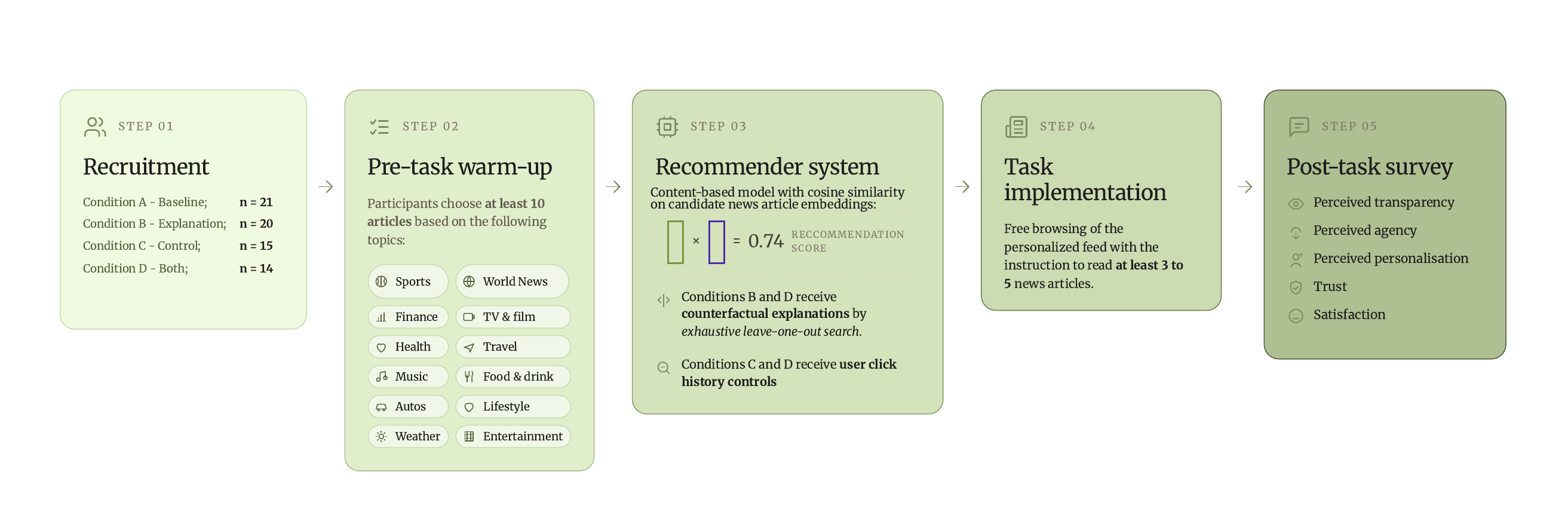}
    \caption{Study procedure for participants, based on the pilot study.}
    \label{fig:procedure}
\end{subfigure}
\begin{subfigure}[b]{0.57\linewidth}
    \centering
    \includegraphics[width=\linewidth]{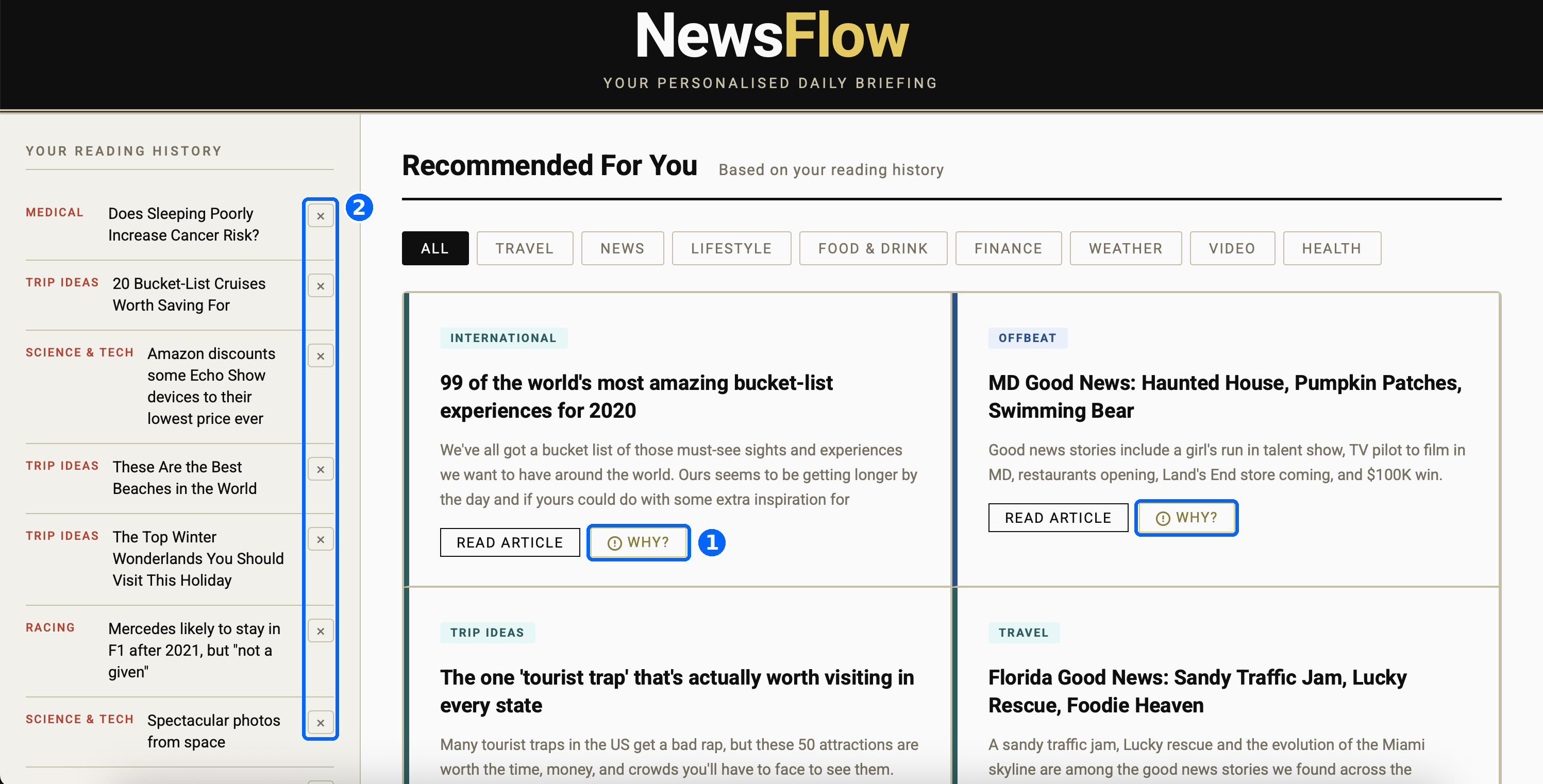}
    \caption{Pilot study main user interface}
    \label{fig:pilot-ui-D}
\end{subfigure}
\hfill
\begin{subfigure}[b]{0.41\linewidth}
    \centering
    \includegraphics[width=\linewidth]{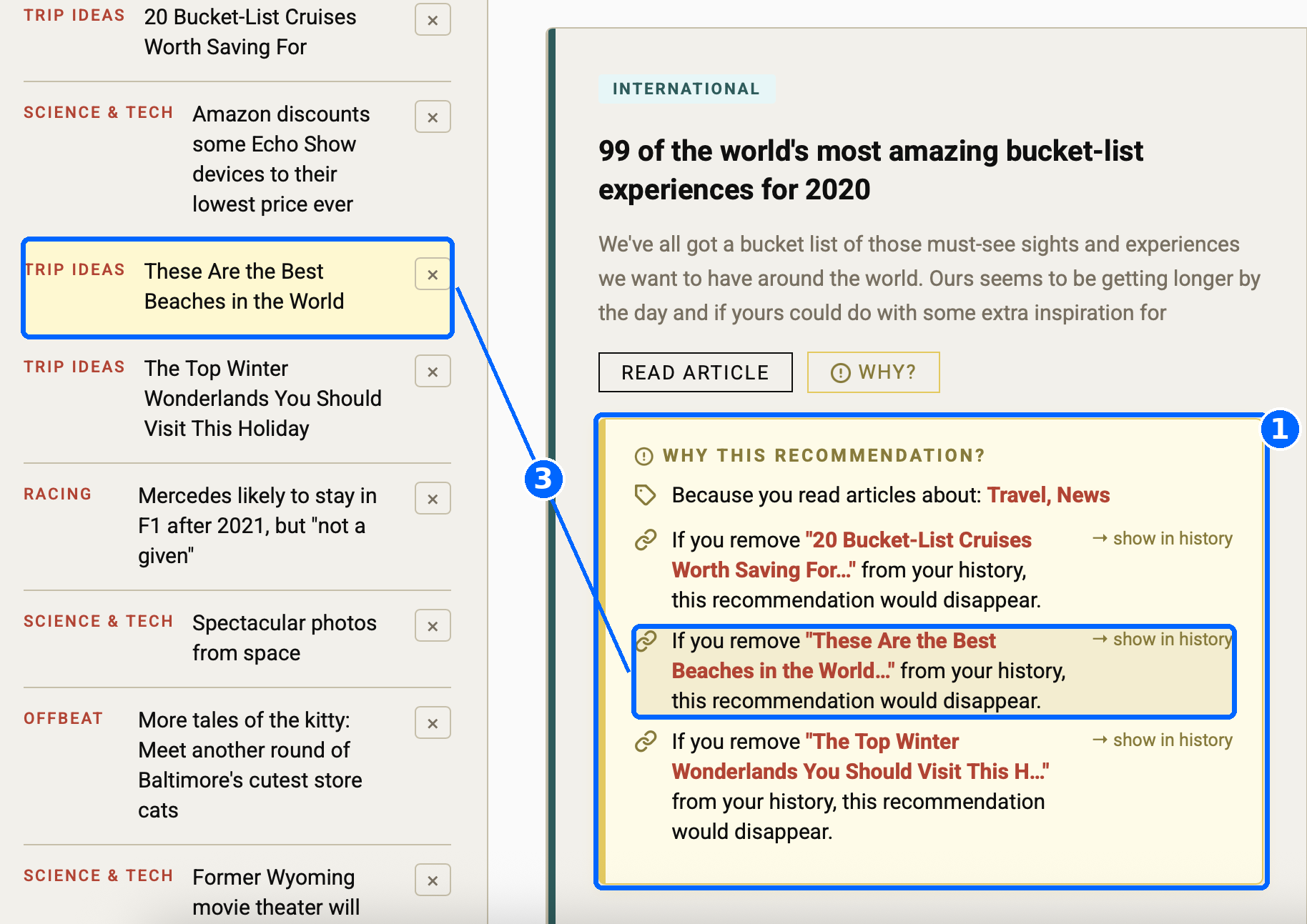}
    \caption{Pilot study explanation and control mechanisms}
    \label{fig:pilot-explanation-control}
\end{subfigure}
\caption{Overview of the pilot study interface and overall study procedure. Panels (a) and (b) show the pilot-study interface and its explanation and control mechanisms, shown here in the explanation + control condition: the "Why?" button opens counterfactual explanation (\ding{182}), the \texttimes{} button removes an article from the reading history (\ding{183}), and clicking "show in history" highlights the corresponding article in the reading history (\ding{184}). Panel (c) summarizes the study procedure, applicable to the pilot, with same structure for the main study, but with some alterations.}
\Description{Three-panel figure. Panel (a) is a screenshot of the NewsFlow interface from the pilot study. A black header reads Newsflow. A left sidebar lists the participant's reading history, each item with a small x button. The main area is titled Recommended For You and shows category filter tabs and article cards, each with Read Article and Why? buttons. Markers on the screenshot point to the Why? button (1) and the x buttons in the sidebar (2). Panel (b) is a closer screenshot of the explanation and control mechanisms. An explanation box titled Why this recommendation? states that the article was recommended because the participant read articles about travel and news. It then lists counterfactual statements of the form: if you remove this article from your history, this recommendation would disappear. Each statement has a how in history link, and a marker (3) shows that clicking it highlights the corresponding article in the sidebar. Panel (c) is a flow diagram of five steps. Step 1, recruitment: condition A baseline, 21 participants; B explanation, 20; C control, 15; D both, 14. Step 2, pre-task warm-up: participants choose at least 10 articles from 12 topic categories. Step 3, recommender system: a content-based model that scores candidate articles by cosine similarity of article embeddings; conditions B and D receive counterfactual explanations from an exhaustive leave-one-out search, and conditions B and D receive history controls. Step 4, task: free browsing of the personalized feed, with an instruction to read at least 3 to 5 articles. Step 5, post-task survey: perceived transparency, agency, personalization, trust, and satisfaction.}
\label{fig:pilot-overview}

\end{figure*}

\section{Pilot Study}
\label{section:pilot}
In this section, we first describe the study design of the pilot and discuss the subsequent results. An overview of the study procedure can be found in Figure~\ref{fig:procedure}. More detailed information on the study setup can be found in the appendix and supplementary materials.
\subsection{Pilot Study Design}
% pilot study design
\label{section:pilot_design}

\OurParagraph{Recruitment.}
Pilot participants were recruited via convenience and snowball sampling, with the study shared through WhatsApp\footnote{\url{https://www.whatsapp.com}}, LinkedIn\footnote{\url{https://www.linkedin.com}}, and Canvas\footnote{\url{https://www.instructure.com/canvas}} (the university's learning management system) with university students, and friends and family of the research team; recipients were encouraged to circulate the link further. Participation was voluntary and uncompensated, with eligibility restricted to those at least 18 years old and comfortable reading news in English. The study was approved by the ethical review board of Eindhoven University of Technology.

Seventy participants completed the pilot, and were randomly assigned across the baseline ( $n=21$, 30\%), explanation only ($n=20$, 28.6\%), control only ($n=15$, 21.4\%), and both explanation and control ($n=14$, 21.0\%) conditions. The sample had a mean age of 31.2 years ($SD=9.1$, range = 21--67), 60.0\% women and 40\% men, and was mostly highly educated (42.9\% master's, 37.1\% bachelor's, 20.0\% doctoral).

\OurParagraph{Pre-task.}
Participants first read an information sheet describing the study's purpose, procedure, expected duration of 10-15 minutes, and data-handling practices. In line with GDPR requirements, the university was identified as the data controller and explained that behavioural and survey data would be pseudonymised and no personal information was collected. During data collection, data was stored on a GDPR-compliant server, Hetzner\footnote{\url{https://www.hetzner.com/}}, located in the European Union and were subsequently transferred to institutional storage. Eligibility was restricted to participants who were at least 18 years old and comfortable reading news in English.

Before beginning, participants gave initial informed consent. To avoid influencing behaviour, participants were not told in advance which condition they were in or the specific hypotheses under investigation. After the main task and survey, participants were debriefed and asked to reconfirm consent before their data was stored. Participants also completed a brief demographic questionnaire covering age, gender, education level, news consumption frequency, familiarity with news recommender systems, and English reading comfort.

For the warm-up phase, participants selected at least 10 news articles spanning across at least three topics of interest from 12 categories (See Figure~\ref{fig:procedure}). These selections were used to construct a warm-up pool of 50 articles, with 70\% drawn from the selected topics and 30\% from the remaining categories. Before starting the main task, participants viewed brief on-screen instructions. Two instructions were shown to all participants and introduced the recommendation feed and reading task. Condition-specific descriptions were shown to participants, where in the explanation conditions the \textit{"Why?"} button was explained, while those in the control conditions received instructions on removing articles from their reading history.

\OurParagraph{Dataset \& Recommender System.}
The pilot study used the training split of the MIND-small dataset \cite{wu-etal-2020-mind}, containing 51,282 Microsoft News articles and associated click logs, with articles being in English and mostly US-centric. Each article was represented by a 384-dimensional all-MiniLM-L6-v2 embedding \footnote{\url{https://huggingface.co/sentence-transformers/all-MiniLM-L6-v2}} generated from its title and abstract. In order to have a clean dataset, articles with titles longer than 10 characters and abstracts longer than 5 characters were retained, leaving 48,579 articles (94.7\%). Because the MIND news article URLs were extracted in 2019, the original article text could not be reliably be retrieved. Therefore, the full article text presented to participants was generated using Claude Haiku 4.5 \footnote{\url{https://www.anthropic.com/news/claude-haiku-4-5}}, based on each article's original title and abstract. 
Each article was constrained to 150--300 words and required a tone appropriate to the article's category, original title and abstract. Participants were informed of this during the post-task debrief. The complete prompt is provided in Appendix~\ref{SEC:GenerationPrompt}.

Recommendations were generated using content-based cosine similarity. Article embeddings were unit-normalized, and participant profiles were L2-normalized after combining selected articles (70\%) with topic preferences collected during the warm-up phase (30\%). Articles were ranked by their cosine similarity to the participant profile, and the 100 highest-scoring unseen articles were retrieved.  

\OurParagraph{Reading-History Control Implementation.}
Removing an article from the reading history triggered a recalculation of the profile based on the remaining active history, followed by re-scoring. Removal, therefore, changed the recommendations themselves rather than merely hiding the article from view.

\OurParagraph{Counterfactual Explanation Implementation.}
Counterfactual explanations were computed using an exhaustive leave-one-out approach, re-computing user embeddings and similarity scores for each removed article. In the explanation conditions, recommendations included a \textit{"Why?"} button revealing a topic-based summary (e.g., \textit{"Because you read articles about: [topics]"}, or a general reference to reading interests if no dominant topic emerged), followed by up to three articles from the user's click history which were identified as counterfactual contributors, each with the statement: \textit{"If you remove '[article title]' from your history, this recommendation would disappear."} Referenced articles were clickable and highlighted the corresponding item in the the history sidebar. An example of this can be seen in Figure~\ref{fig:pilot-explanation-control}.

\OurParagraph{Task Implementation \& User Interface.}
The main task asked participants to read three to five articles from their personalized feed. This target was stated in the instructions but not strictly enforced; the only hard requirement was a minimum task duration of two minutes before proceeding to the post-task survey, to discourage rushed completion. 

The user interface followed a newspaper-inspired visual design (Figure~\ref{fig:pilot-ui-D}), with article cards showing only the headline and abstract. Selecting \textit{"Read Article"} opened a pop-up with the full text of the article. Participants could refresh the feed after reading an article or after removing an article from their history, in the user control conditions. In both cases, a nudge bar signaled that updated recommendations were available; clicking it regenerated the feed based on the participant's most recent reading history.

\OurParagraph{Post-task Survey.}
Participants completed a post-task questionnaire measuring the study's main constructs defined in Section~\ref{section:ResearchQuestions}. The order of the construct blocks and the order of items within each block were randomized independently for each participant. Two attention checks remained at fixed relative positions within their respective blocks.
The post-hoc survey measured five constructs. 

\textbf{Perceived Transparency} (e.g., \textit{"I understood why the articles were recommended to me"}) was measured using researcher-developed items based on the subjective system-aspect framework of \citet{knijnenburg2012explaining}. 

\textbf{Perceived Agency} (e.g., \textit{"During browsing, I had a say in what the recommender showed me"}) was also measured using researcher-developed items informed by the control constructs of \citet{knijnenburg2012explaining} and \citet{tsai2021effects}. Three items assessed participants' perceived ability to steer the recommendations, while a fourth assessed the actionability of the available controls. 

\textbf{Perceived Personalization} (e.g., \textit{"This recommender understands my news interests"}) was adapted from \citet{knijnenburg2012explaining} and \citet{komiakandbenbasatPersonalization}. All three constructs were measured on 7-point Likert scales ranging from 1 (\textit{Strongly disagree}) to 7 (\textit{Strongly agree}).

\textbf{Trust} (e.g., \textit{"This news recommender is dependable"}) was adapted from the Trust in Automated Systems scale developed by \citet{Jian01032000}. 

\textbf{Satisfaction} (e.g., \textit{"Overall, I am satisfied with this news recommender"}) was adapted from \citet{knijnenburg2012explaining} and \citet{PuSatisfaction}. These items were also measured on 7-point scales ranging from 1 (\textit{Not at all}) to 7 (\textit{Extremely}).

The survey also included manipulation and comprehension checks. The first manipulation check item assessed whether participants recalled seeing explanations during the browsing phase: \textit{"During the browsing phase, I saw explanations for why articles were recommended to me."} The second item measured self-reported use of the history-removal feature: \textit{"During the browsing phase, I removed one or more articles from my reading history."}. Participants in the explanation conditions were asked what removing a historical news item would most likely do \textit{"according to the explanation"} whereas participants in the control conditions were asked what removing an article from their reading history would most likely do \textit{"according to the system."}. The correct responses were \textit{"Change future recommendations related to that item"} and \textit{"Change the recommendations you see in your feed"}, respectively. 

An additional item served as a control variable to capture the perceived influence of the warm-up procedure (\textit{"The initial topic selection affected what I saw in my feed"}). Two attention checks with predetermined correct responses were embedded within the randomized sections. Need for Cognition was assessed with two items informed by \citet{Cacioppo01061984} (\textit{"I enjoy thinking in depth about complex problems"} and the reverse-scored \textit{"I prefer simple explanations over detailed ones"}), on a 7-point Likert scale (1 = \textit{Strongly disagree}, 7 = \textit{Strongly agree}). The survey ended with an optional open-text feedback item. Before final submission, participants received a full debrief disclosing the study's actual purpose and were asked to reconfirm consent; data from those who withdrew were deleted and excluded from analysis. Complete item wording, response anchors, and source attributions are provided in the appendix.

\begin{table*}[t!]
\centering
\caption{Manipulation (MC1), attention, and comprehension (COMP-E, COMP-C) check pass rates by condition for the Pilot Study. Note that values indicate the number and percentage of participants who passed each check. COMP-E was administered only in conditions B and D, and COMP-C only in conditions C and D. Dashes indicate that the corresponding check was not administered in that condition.}
\label{tab:pilot-manip}

\begin{tabular}{lccccc}
\toprule
Condition & $n$ & MC1 pass & Attention pass & COMP-E pass & COMP-C pass \\
\midrule
A & 21 & 18 (86\%) & 17 (81\%) & --- & --- \\
B & 20 & 17 (85\%) & 14 (70\%) & 18 (90\%) & --- \\
C & 15 & 12 (80\%) & 15 (100\%) & --- & 13 (87\%) \\
D & 14 & 12 (86\%) & 13 (93\%) & 11 (79\%) & 14 (100\%) \\
\bottomrule
\end{tabular}

\vspace{0.5em}
\begin{minipage}{0.9\linewidth}

\end{minipage}
\end{table*}

\begin{table*}[t!]
\centering
\caption{Construct Reliability and Means by Condition for the Pilot Study. Note that $\alpha$ = Cronbach's alpha; AVE = average variance extracted. A = Baseline, B = Explanation, C = Control, D = Both. All scales range 1--7.}
\label{tab:pilot-descriptives}
\small
\begin{tabular}{lcccccc}
\toprule
& & & \multicolumn{4}{c}{$M$ ($SD$)} \\
\cmidrule(lr){4-7}
Construct & $\alpha$ & AVE & A & B & C & D \\
\midrule
Trust & 0.825 & 0.633 & 3.70 (1.18) & 4.53 (1.05) & 4.25 (1.16) & 4.68 (0.79) \\
Satisfaction & 0.957 & 0.914 & 3.86 (1.51) & 4.41 (1.64) & 4.42 (1.48) & 4.93 (1.45) \\
Transparency & 0.901 & 0.801 & 4.38 (1.50) & 5.27 (1.41) & 4.76 (1.37) & 5.76 (0.68) \\
Agency & 0.843 & 0.604 & 4.43 (1.28) & 4.69 (1.50) & 4.77 (1.04) & 5.23 (1.14) \\
Personalization & 0.902 & 0.718 & 4.01 (1.35) & 4.18 (1.48) & 4.39 (1.17) & 4.69 (0.86) \\
\bottomrule
\end{tabular}
\vspace{0.5em}
\begin{minipage}{0.95\linewidth}
\end{minipage}
\end{table*}

\subsection{Pilot Study Results}
\label{section:pilot_results}
\OurParagraph{Randomization, Manipulation and Attention Checks.}
 Randomization was successful across all measured covariates (one-way ANOVAs and chi-square tests, all $p > 0.17$; See Table~\ref{tab:app-pilot-balance} in the appendix). Manipulation, attention, and comprehension checks are reported in Table~\ref{tab:pilot-manip}. Explanation awareness and attention checks were each passed by 84.3\% (59/70) of participants overall, with attention-check performance somewhat lower in condition B (70\%). Comprehension checks were condition-specific, with 85.3\% correct on COMP-E (explanation conditions) and 93.1\% correct on COMP-C (control conditions). Overall, these results indicate the manipulations were understood and functioned as intended, aside from weaker attention-check performance in condition B. Another check we conducted was to investigate the behavioral data. In particular, we report that 8/15 (control condition) and 3/14 participants (explanation and control condition) removed at least one news article from their click history. This indicated that the control mechanism was not necessarily universally utilized.

\OurParagraph{Descriptive Statistics.}
Internal consistency, assessed via Cronbach's alpha, was good to excellent for all five multi-item constructs, with all alphas exceeding 0.80 (See Table~\ref{tab:pilot-descriptives}). Average variance extracted (AVE) exceeded the 0.50 threshold for convergent validity for all constructs, and all items loaded most strongly on their intended construct. Discriminant validity was supported, with the highest inter-construct correlation (Satisfaction--Personalization, $r = 0.788$) remaining below the 0.85 threshold of concern. The 2-item Need for Cognition scale showed poor reliability ($\alpha = 0.458$) and is retained only as an exploratory covariate. 

\begin{figure}[tb]
    \centering
    \includegraphics[width=\linewidth]{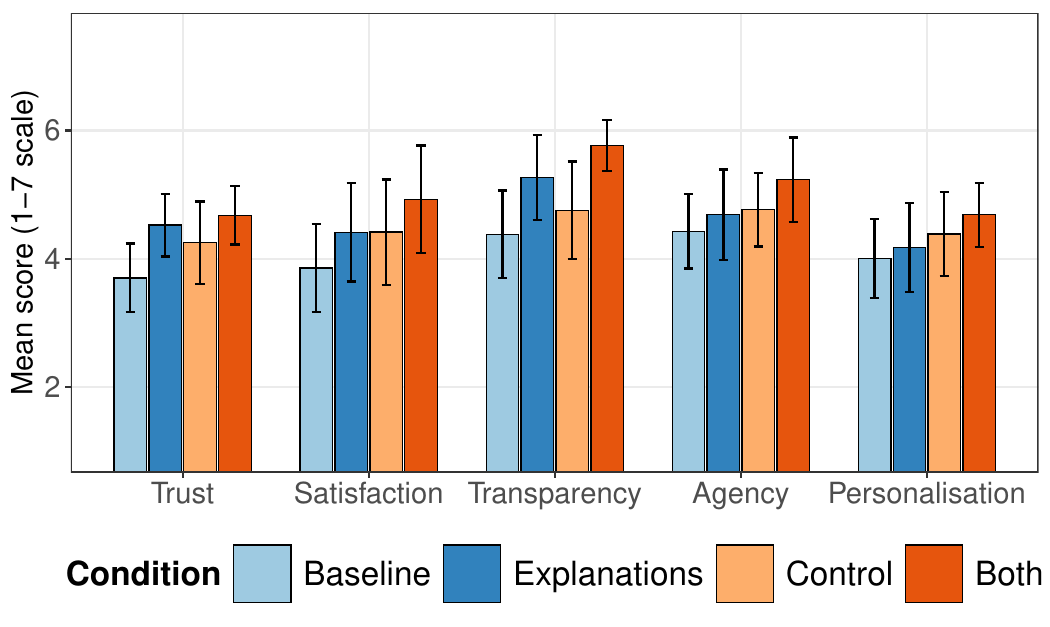}
    \caption{Pilot study construct means by condition, with 95\% confidence intervals.}
    \Description{Grouped bar chart of mean scores on a 1 to 7 scale for five constructs from the pilot study: trust, satisfaction, transparency, agency, and personalization. Each construct has four bars, one per condition: baseline, explanation, control, and both, with 95 percent confidence interval whiskers. Baseline has the lowest mean on every construct and both has the highest. Explanation and control fall in between, with explanation higher than control on trust and transparency, and similar or slightly lower on satisfaction, agency, and personalization. Transparency has the highest means overall, rising from about 4.4 for baseline to about 5.8 for both. Trust, satisfaction, and personalization are lower, with means between about 3.7 and 4.9. Confidence intervals are wide and overlap substantially across conditions.}
    \label{fig:pilot-means}
\end{figure}

\OurParagraph{Main Findings.}
Given the pilot's small condition sizes ($n = 14$--$21$), differences between conditions are reported descriptively. Figure~\ref{fig:pilot-means} displays mean scores (95\% CI) for all five constructs across the four conditions (values also reported in Table~\ref{tab:pilot-descriptives}). Full inferential results from the pilot are reported in the supplementary materials for completeness, but are not treated as confirmatory given the sample size.
Overall, we find that the explanation together with control showed the highest mean scores across all five constructs, with the baseline condition showing the lowest scores. Taken together with our comprehension and click behaviour checks, changes were made to the main study for an improved design. The main study design in Section ~\ref{section:main_design} summarizes the learnings and design changes from the pilot study.

\section{Main Study}
\label{section:main}
% main study design
In a similar structure, we first describe the changes to each of the study design steps and then discuss the results of the main study.
\subsection{Main Study Design}
\label{section:main_design}
\OurParagraph{Recruitment.}
To achieve a sufficient sample size, participants for the main study were recruited via Prolific\footnote{\url{https://prolific.com}}, an online participant recruitment platform. Participants received a fixed payment of \pounds1.68, equivalent to an hourly rate of \pounds8.02 based on median completion time. Eligibility was restricted, using Prolific's platform-level screening criteria, to individuals aged 18 or older, resident in the United Kingdom, and fluent in English. The latter two criteria were chosen to align with the main study's UK-focused news dataset. The updated main study was also approved by the ethical review board of Eindhoven University of Technology.

A total of $N = 258$ participants completed the main study and were distributed approximately evenly across the four experimental conditions: baseline (A; $n = 65$, 25.2\%), explanation only (B; $n = 67$, 26.0\%), control only (C; $n = 62$, 24.0\%), and both explanation and control (D; $n = 64$, 24.8\%). Participants had a mean age of 38.2 years ($SD = 11.9$, range = 18--80). The sample comprised 52.7\% women, 46.9\% men, and 0.4\% non-binary participants. In terms of educational attainment, the largest proportion held a bachelor's degree (35.7\%), followed by a master's degree (28.3\%), post-secondary or vocational education (12.0\%), upper secondary education (10.5\%), lower secondary education (5.8\%), and short-cycle higher education or a doctoral degree, each accounting for 3.9\% of the sample. 

\OurParagraph{Pre-task.}
Almost all of the pre-task instructions stayed consistent with the pilot (See Section~\ref{section:pilot_design}). One addition that was made were three items that measured attitudes towards AI-based content recommendations. We added these because attitudes towards algorithmic news selection vary widely between people and may shape how they evaluate a recommender \citep{Thurman19970}; we used them to check balance across conditions. The measure followed \citet{Starke02012025}, who adapted the items from \citet{SMIT201415} and \citet{Thurman19970}. An example item was \textit{"Automatic recommendations by AI are a good way to follow what goes on in society."}. Responses were recorded on a 7-point scale ranging from 1 (\textit{Do not agree at all}) to 7 (\textit{Fully agree}). Unlike the pilot's news categories described in Figure~\ref{fig:procedure}, the main study used the UK-based IDEA dataset \cite{Heitz2024IDEA}, comprising of 23 categories, including country-specific news for the UK, US and Australia.

\OurParagraph{Dataset and Recommender System.}
To address concerns that the pilot's news articles were outdated and US-centric, the main study used the IDEA dataset \cite{Heitz2024IDEA}: 10,954 articles from six UK outlets collected between 21 November and 7 December 2023, from \textit{The Guardian}\footnote{\url{https://www.theguardian.com}} (32.7\%), \textit{The Independent}\footnote{\url{https://www.independent.co.uk}} (30.7\%), \textit{Evening Standard}\footnote{\url{https://www.standard.co.uk}} (16.0\%), \textit{i News}\footnote{\url{https://inews.co.uk}} (8.0\%), \textit{Sky News}\footnote{\url{https://news.sky.com}} (6.8\%), and the \textit{BBC}\footnote{\url{https://www.bbc.co.uk/news}} (5.9\%).

After removing duplicates, 7,957 articles remained; excluding titles shorter than 10 characters or abstracts shorter than 5 characters left a final pool of 7,953 articles. Unlike the pilot, participants were shown the original published article text where available. Full text was retrieved directly from the source URL for 7,407 articles (93.1\%), while the remaining 546 (6.9\%) were generated from the article's genuine title and abstract, following the pilot's procedure (Appendix~\ref{SEC:GenerationPrompt}).

In response to pilot feedback that the feed could become overly concentrated on a single topic, a category-diversity constraint was added for the main study. One participant noted the feed became dominated by a subject after a single warm-up selection, and another described feeling \textit{"caught in a filter bubble."} Within any sliding window of 10 consecutive recommendations, no more than three articles from the same category were allowed; when candidates could not satisfy this, it was relaxed and the list completed in similarity order. The constraint was applied identically across all four conditions, affecting overall feed composition without interacting with the experimental manipulations.

% Figure 2: Main study interface
\begin{figure*}[t!]
\centering
\begin{subfigure}[b]{0.57\linewidth}
    \centering
    \includegraphics[width=\linewidth]{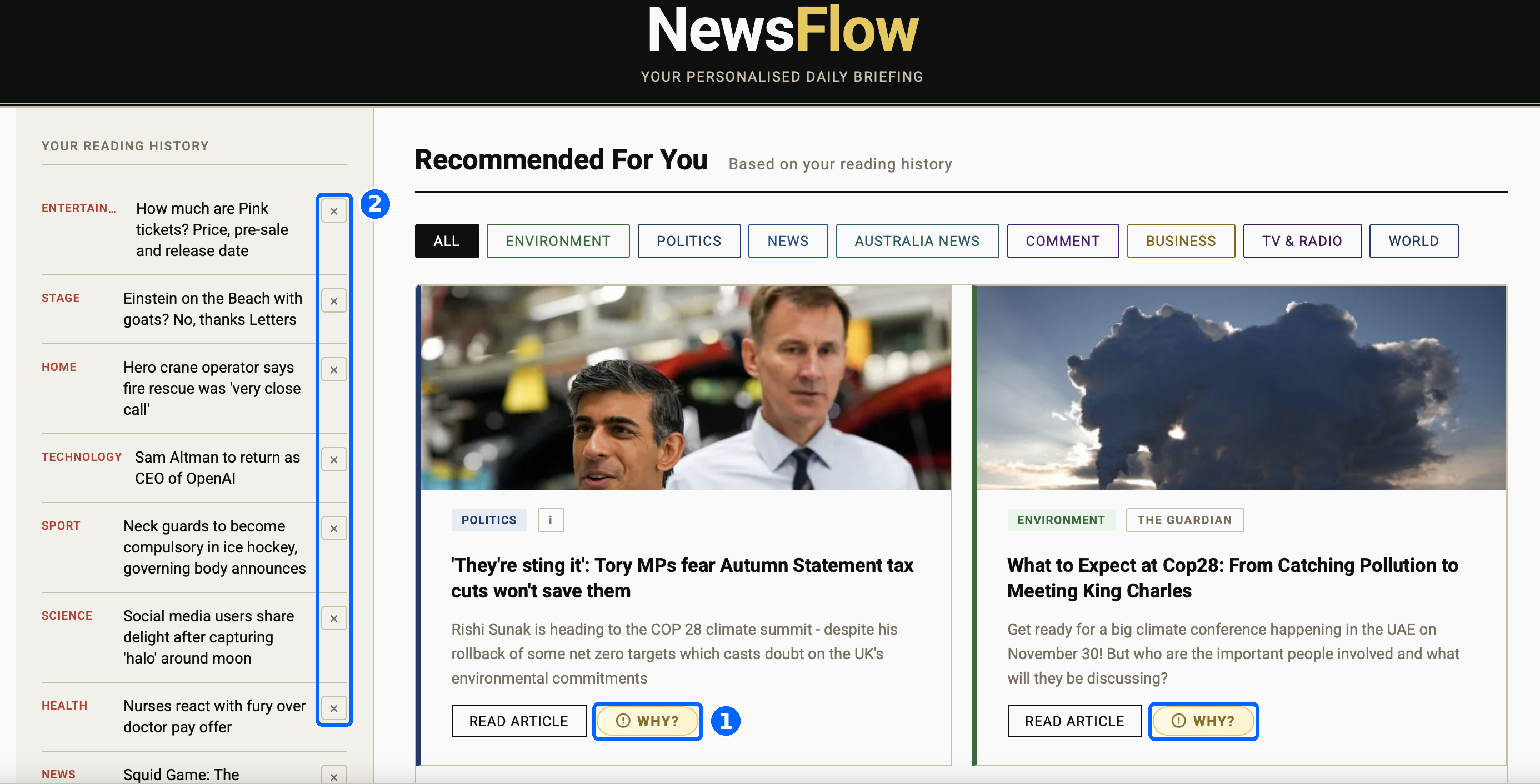}
    \caption{Main-study main user interface}
    \label{fig:main-ui}
\end{subfigure}
\hfill
\begin{subfigure}[b]{0.41\linewidth}
    \centering
    \includegraphics[width=\linewidth]{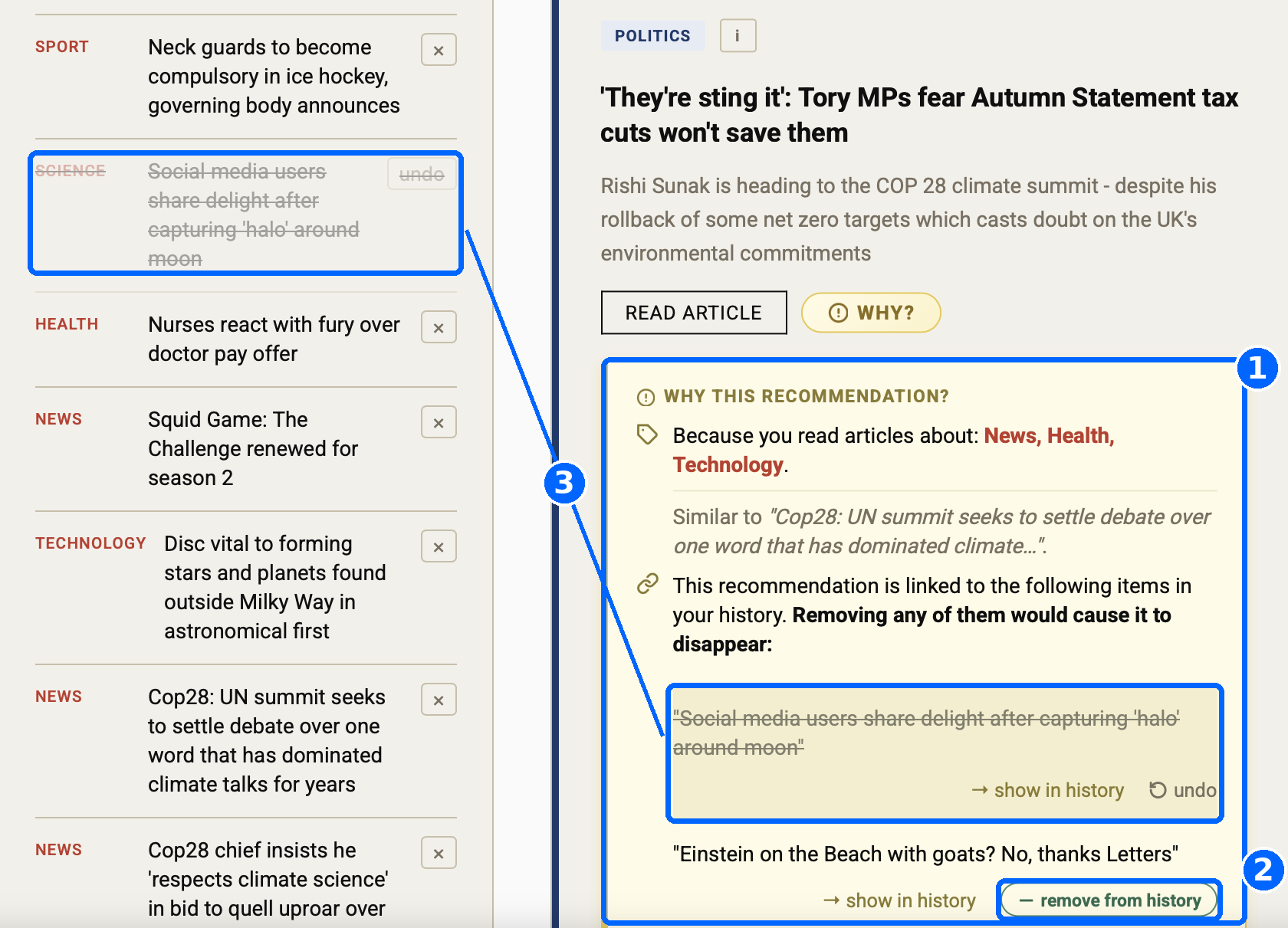}
    \caption{Main-study explanation and control mechanisms}
    \label{fig:main-explanation-control}
\end{subfigure}
\caption{Overview of the main-study interface. Panel (a) shows the main recommendation feed; panel (b) shows the counterfactual explanation panel and reading-history removal mechanism, shown here in the explanation + control condition: the "Why?" button opens the counterfactual explanation (\ding{182}), articles can be removed from the reading history via the \texttimes{} button or directly from the explanation panel (\ding{183}), and a removed article is struck through in both the explanation and the reading history, where it can be undone (\ding{184}).}
\Description{Two-panel screenshot of the main-study NewsFlow interface. Panel (a) shows the main feed. A black header reads NewsFlow. A left sidebar titled Your Reading History lists seven past articles, each with a category label and a small x button that removes the article from the history. The main area is titled Recommended For You, based on your reading history, with category filter tabs (All, Environment, Politics, News, Australia News, Comment, Business, TV and Radio, World) above two article cards. Each card has a photo, a headline, a short abstract, and Read Article and Why? buttons. Markers show the Why? button (1) and the x buttons in the sidebar (2). Panel (b) shows the explanations and removal mechanisms in the explanation plus control condition. An explanation box titled Why this recommendation? states that the article was recommended because the participant read articles about news, health, and technology, names a similar article, and lists history items whose removal would make the recommendation disappear. Articles can be removed directly from this explanation box: each listed item has a show in history link, and a remove from history button (2). A removed item is struck through with an undo option, both in the explanation box and in the reading history sidebar (3), where a line connects the two.}
\label{fig:main-overview}
\end{figure*}

\OurParagraph{Reading-History Control Implementation.}
The control feature implementation was kept the same as the pilot.

\OurParagraph{Counterfactual Explanation Implementation.}
% Information on the counterfactual explanation implementaton we used, including the wording
The added diversity rule in the recommender system complicated the finding of explanations and required revising the counterfactual explanation logic. Whereas the pilot tested only single-item removals (displaying up to three), the main study used a three-tier procedure that escalated from individual to group-based perturbations of a participant's reading history, stopping at the first tier that produced a genuine counterfactual. A counterfactual was genuine only if the target article disappeared entirely from the ranked candidate list. Tier 1 tested single-article removals as in the pilot with the leave one out approach. Articles were included if their removal caused the target article to disappear from the ranked list. Up to three counterfactual articles were shown, ordered by the magnitude of the resulting score reduction. If none were found, then Tier 2 tested the joint removal of all articles in the user's click history in a single category. For instance, if two individual articles in the same category each reduce the target's score without causing it to disappear, we remove them together and check whether that combined removal causes the target to disappear. If Tier 2 also failed, then Tier 3 tested pairs drawn from the eight articles with the largest individual score reductions in Tier 1, to catch cases where two articles jointly caused the recommendation but neither alone was sufficient. 

The counterfactual explanation wording was also revised for the main study. In the pilot, wording nudged users toward removing an article. This proved frustrating in the explanation-only condition, where removal wasn't possible, and likely contributed to lower satisfaction with that condition. In the combined explanation and control condition, wording remained tied to the removal feature (See Figure~\ref{fig:main-explanation-control}. Participants could remove the referenced article inline without leaving the panel. In the explanation-only condition, the same relationship was reframed as a counterfactual about past behaviour, (\textit{"Had you not clicked or read this article, this recommendation would not have been suggested"}).

\OurParagraph{Task Implementation \& User Interface.}
Participants had to read at least three articles and browse for at least three minutes. This was up from two in the pilot and was enforced before proceeding. Moreover, a live status text showed the remaining requirements, and a pop-up signaled when both were met while still allowing continued browsing. These changes were introduced because a number of pilot participants failed to reach the post-task survey; the pop-up was therefore added to clearly signal when participants were eligible to proceed. 

The main study retained the pilot's overall visual design (See Section~\ref{section:pilot_design} for details). An overview of the updated user interface can be found in Figures~\ref{fig:main-ui} and ~\ref{fig:main-explanation-control}. Article cards now included images from the IDEA dataset and category tabs were colour-coded for easier readability. Additionally, article removal, previously possible only via the sidebar, saw low uptake in the pilot. We therefore added a second pathway allowing removal directly from the explanation panel in condition D, while the sidebar remained the general mechanism in both user control conditions.

\OurParagraph{Post-task Survey.}
The core construct measures were unchanged from the pilot. However, the main study added a multi-select item asking participants why they did or did not engage with the explanation or removal features. Details can be found in Appendix~\ref{app:why-reasons}. Participants were informed that most of the articles were drawn from published UK news coverage. In line with Prolific policy, withdrawing consent meant no completion code or payment, whereas reconfirming consent led to a completion code and payment via Prolific.

\subsection{Main Study Results}
% results
\label{sec:main_results}
\OurParagraph{Data Screening and Exclusions.}
There were three subsamples that were used to report the results of the study. The full sample ($N = 258$) is used for the preliminary analyses reported in this section. The attention-check-passed subsample ($N = 242$, 93.8\% of the full sample) is used for the exploratory factor analysis (EFA). Lastly, the subsample passing both the attention check and MC1 ($N = 180$) is used for the confirmatory factor analysis and the structural equation model, which constitutes the final reported specification for hypothesis testing.

\OurParagraph{Randomization, Manipulation and Attention Checks.}
Randomization was successful across all measured covariates. Full test statistics for all variables are reported in Appendix~\ref{app:main-balance}.
Explanation awareness showed an overall pass rate of 72.5\% (187/258). Overall, attention checks were passed by 93.8\% (242/258). Comprehension checks were condition-specific: COMP-E (conditions B, D) was answered correctly by 77.5\% of eligible participants overall; COMP-C (conditions C, D) was answered correctly by 86.5\% of eligible participants. Correct-response rates for article removal were near ceiling when the feature was unavailable but low when it was available, since only a minority of participants who had access used it. Full pass rates by condition are reported in Table~\ref{tab:main-manip}.

\begin{table*}[htbp]
\centering
\caption{Manipulation and Attention Check Pass Rates by Condition for the Main Study. Note that A = Baseline, B = Explanation, C = Control, D = Both. MC2 is a behavioral self-report, not an exclusion criterion; the correct response is "no" for conditions without removal available (A, B) and "yes" for conditions with removal available (C, D). COMP-E was shown only to conditions B and D; COMP-C was shown only to conditions C and D. Dashes indicate the check was not administered to that condition.}
\label{tab:main-manip}
\begin{tabular}{lcccccc}
\toprule
Condition & $n$ & MC1 pass & MC2 correct & Attention pass & COMP-E pass & COMP-C pass \\
\midrule
A & 65 & 45 (69\%) & 64 (98\%) & 59 (91\%) & --- & --- \\
B & 67 & 52 (78\%) & 64 (96\%) & 64 (96\%) & 53 (80\%) & --- \\
C & 62 & 46 (74\%) & 13 (21\%) & 56 (90\%) & --- & 52 (84\%) \\
D & 64 & 44 (69\%) & 15 (23\%) & 63 (98\%) & 47 (75\%) & 57 (89\%) \\
\bottomrule
\end{tabular}
\vspace{0.5em}
\begin{minipage}{0.9\linewidth}
\end{minipage}
\end{table*}

\OurParagraph{Descriptive Statistics.}
Construct means (1--7 scale) by condition are reported in Table~\ref{tab:main-descriptives}. Unlike the pilot, condition A (baseline) numerically outperformed condition D on Trust, Satisfaction, and Personalization, while Transparency and Agency showed the expected pattern of condition D scoring highest. Item-level descriptives (19 items; A2 excluded per the EFA result) showed no floor or ceiling concerns, with item means ranging from 4.39 to 5.47 and skewness within a normal range ($-1.22$ to $-0.42$). 

\begin{table}[htbp]
\centering
\caption{Construct Means and SDs by Condition (Main Study). Values are $M$ ($SD$). A = Baseline, B = Explanation, C = Control, D = Both. All scales range 1--7.}
\label{tab:main-descriptives}
\begin{tabular}{lcccc}
\toprule
Construct & A & B & C & D \\
\midrule
Trust & 4.79 (1.28) & 4.71 (1.24) & 4.55 (1.32) & 4.50 (1.31) \\
Satisfaction & 5.23 (1.31) & 5.14 (1.22) & 5.18 (1.25) & 4.84 (1.36) \\
Transparency & 5.28 (1.14) & 5.46 (1.09) & 4.98 (1.61) & 5.36 (1.03) \\
Agency & 4.61 (1.17) & 4.50 (1.14) & 4.71 (1.38) & 4.77 (1.09) \\
Personalization & 5.27 (1.04) & 4.95 (1.30) & 4.96 (1.33) & 4.80 (1.27) \\
\bottomrule
\end{tabular}
\vspace{0.5em}
\begin{minipage}{0.85\linewidth}
\end{minipage}
\end{table}

\OurParagraph{Behavioral Data.}
Median task completion time was approximately 4 minutes across conditions (overall $M = 299.5$s, $SD = 157.1$s), with the Control condition showing the longest completion time ($M = 342.8$s) and Explain condition the shortest ($M = 267.0$s). Task time differed little by condition (full sample, $N = 258$; Kruskal--Wallis $p = .184$); the means in the remaining conditions were 295\,s (Base) and 296\,s (Explain+Control). Participants with reading-history control (Control and Explain+Control) spent about 11\% longer on the task than those without it (2$\times$2 ANOVA on log task time: $F = 3.97$, $p = .047$; model-based estimate on the log scale); the Explanation main effect ($p = .110$) and the interaction ($p = .725$) were not significant. Total article reading time did not differ significantly by condition (Kruskal--Wallis $p =.273$; Control $p =.095$, Explanation $p =.408$). Appendix~\ref{app:time} reports the same comparisons for the analytic sample. Participants viewed explanations (Explain and Explain+Control) at similar rates ($M = 1.61$ and $M = 1.67$ views, respectively). History removals were more frequent in the Explain+Control condition ($M = 0.72$) than in the Control condition ($M = 0.37$). Warm-up article selection did not differ meaningfully by condition ($M$ range: 12.90--14.46), consistent with the randomization balance check on this variable. Full behavioral descriptives across all 20 logged variables, by condition, are reported in Appendix~\ref{tab:app-behavioral-data}. 

\OurParagraph{Stated reasons for feature (dis)engagement.} Among participants who viewed explanations ($n = 96$), the top reasons were epistemic rather than instrumental. Curiosity about why an article was recommended was cited by 74.0\%, and wanting to check the recommendation made sense by 53.1\%. Only 21.9\% cited agency-oriented motivations, wanting to influence future recommendations. Among participants who did not see explanations, or were unsure ($n = 35$), the most commonly cited reasons were being focused on reading the articles themselves (51.4\%), not noticing the feature was available (48.6\%), and trusting the recommendations without feeling a need for an explanation (45.7\%).

This pattern reversed for the smaller group who actively removed articles ($n = 28$): the two most common reasons were instrumental (wanting to see if removal would change recommendations, 50.0\%; wanting more control over the feed, 39.3\%), with curiosity cited third (32.1\%). Among participants who did not remove any articles ($n = 96$), the most commonly cited reasons were being satisfied with their recommendations as they were (50.0\%), being focused on reading rather than actively curating (28.1\%), and being unsure why removal would matter given they had chosen the articles themselves (19.8\%). One free-text response in this branch --- \textit{"For some news, I only read the headline and do not want to go into details, but I would still want to keep them in my preference"}--- illustrates a distinction some participants drew between disengaging with an article's content and wanting it removed from their profile

This asymmetry suggests that explanation-viewing and reading-history control may engage participants through different psychological pathways: sense-making versus deliberate control-seeking. Full response distributions by branch and condition are reported in Appendix~\ref{app:why-reasons}.

\OurParagraph{Measurement Model Development.}
\label{sec:efa}
Question items and subjective constructs were validated using exploratory and confirmatory factor analysis (EFA, CFA), with items treated as ordered categorical indicators and estimated via WLSMV in Mplus (Version 9)\footnote{\url{https://statmodel.com/}}.

An EFA on the five hypothesized constructs (Trust, Satisfaction, Transparency, Agency, Personalization) was estimated on participants who passed the attention checks ($N = 242$), supporting a five-factor solution, $\chi^2(100) = 141.66$, $p = .004$, RMSEA $= .041$, CFI $= .998$, TLI $= .997$, SRMR $= .014$. One item (A2) cross-loaded similarly on Agency and Personalization and was dropped from the Agency composite.

A CFA on the reduced item set was estimated on the stricter subsample of participants who passed both the attention check and the manipulation check ($N = 180$), confirming the five-factor structure with excellent fit, $\chi^2(142) = 167.35$, $p = .072$, RMSEA $= .031$, CFI $= .999$, TLI $= .998$, SRMR $= .022$. All standardized loadings were significant ($\lambda = .745$--$.959$, $p < .001$), and internal consistency was good to excellent for all constructs ($\alpha = .770$--$.957$). Personalization, however, correlated so strongly with Satisfaction ($r = .875$) that the two constructs could not be reliably distinguished, exceeding the .85 threshold conventionally used to flag insufficient discriminant validity \citep{kline_principles_2023}. Personalization was therefore excluded from the structural model reported below. Full factor loadings, fit comparisons, and inter-factor correlations are reported in Appendix~\ref{app:factor-loadings} and ~\ref{app:cfa-tables}. 

\begin{figure*}[tp]
    \centering
    \includegraphics[width=\linewidth]{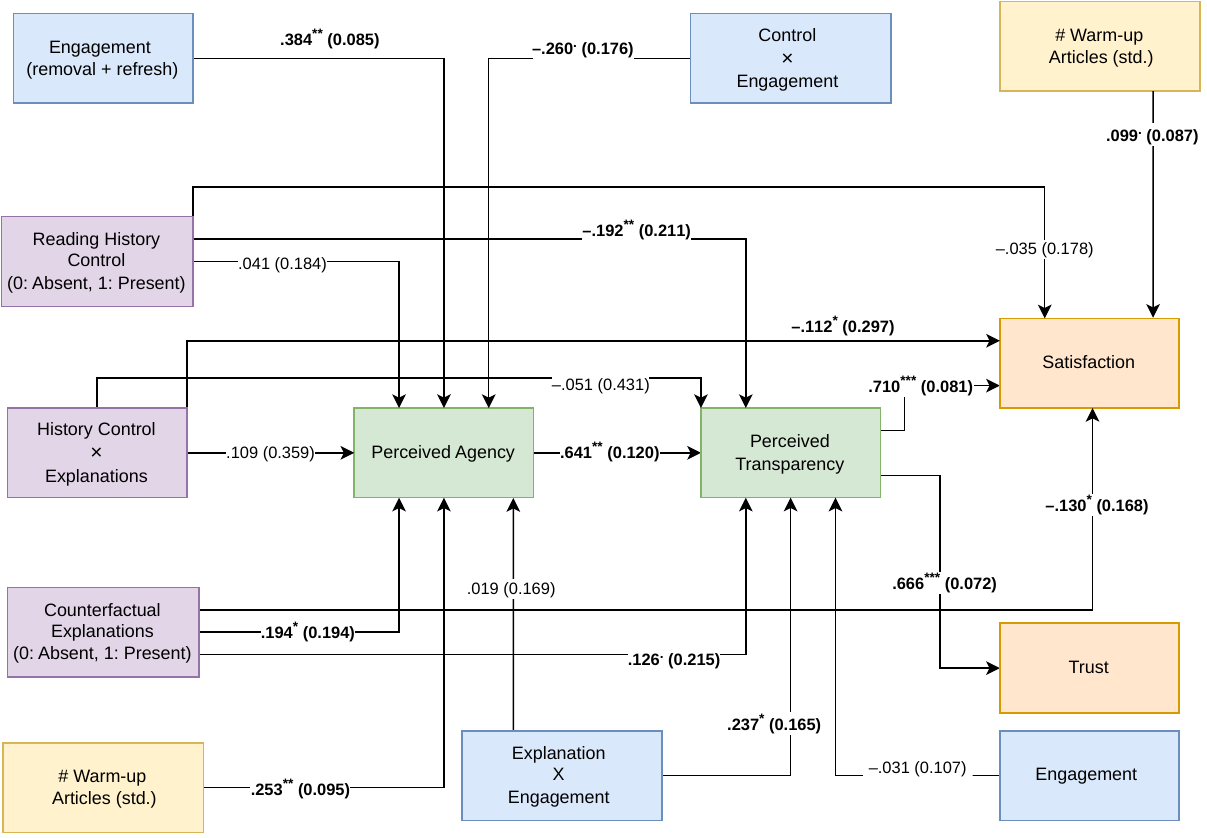}
    \caption{Final structural model with standardized path coefficients ($\beta$) and standard errors in parentheses. Arrows indicate the direction of estimated effects; labels show $\beta$ with its standard error. Coefficients in bold are significant at $p < .10$ or lower; coefficients in regular font are non-significant paths retained in the model. Boxed marked "\texttimes{}" represent interaction terms. Boxes are color-coded by category: purple = objective system aspects (conditions and their interaction), green = subjective system aspects (mediators), orange = user experience outcomes, yellow = pre-task warm-up covariate, blue = in-task engagement covariate and its interactions. $^{\cdot}p<.10$. $^{*}p<.05$. $^{**}p<.01$. $^{***}p<.001$.}
    \Description{Path diagram of the final structural equation model, with standardized coefficients and standard errors printed on each arrow. Left: reading history control, the interaction of control and explanations, and counterfactual explanations. Center: perceived agency, which predicts perceived transparency. Right: satisfaction and trust. Transparency strongly predicts both satisfaction and trust. Agency has no direct path to satisfaction or trust, and none of the conditions has a direct path to trust. Counterfactual explanations positively predict agency, marginally predict transparency, and negatively predict satisfaction directly. Reading history control does not significantly predict agency or satisfaction, and negatively predicts transparency. The control by explanations interaction has no significant paths to agency or transparency and a negative direct path to satisfaction. Covariates: engagement (removals plus refreshes) and the number of warm-up articles positively predict agency; control by engagement has a marginal negative path to agency; explanation by engagement has a positive path to transparency; and warm-up articles have a marginal positive path to satisfaction.}
    \label{fig:final-model}
\end{figure*}

\OurParagraph{Structural Equation Model.}
\label{sec:sem}
The final structural model (SEM) was estimated on the same subsample used for the CFA using WLSMV with Trust, Satisfaction, Transparency, and Agency specified as correlated latent factors, excluding  Personalization. The SEM was constructed based on our conceptual model in Figure~\ref{figure:conceptualmodel}. Conditions Explanation and Control were represented by two grand-mean centered dummies along with their interaction. User interaction behavior was represented by a combined engagement covariate (feed refreshes plus history removals, grand-mean centered). To check for moderation we added this engagement covariate's interactions with Control and Explanation. A  standardized warm-up engagement covariate was added, representing the number of articles selected during the cold-start phase. We tested all possible paths from our experimental conditions and engagement factors on the latent constructs and kept those that were significant. The resulting SEM followed closely our conceptual model, with engagement factors moderating  Agency and Transparency but not affecting Satisfaction and Trust, see Figure~\ref{fig:final-model} and Table~\ref{tab:app-sem-paths} (in Appendix~\ref{app:sem-tables}). 
Also the latent constructs follow the structure of our conceptual model in which Transparency strongly predicted both Satisfaction (H6c: $b = .719$, $\beta = .710$, $p < .001$) and Trust (H6d: $b = .621$, $\beta = .666$, $p < .001$). However, Agency was found to not directly affect satisfaction and trust (H6a\&b), but indirectly via Transparency ($b = .829$, $\beta = .641$, $p < .001$).  Model fit was excellent: $\chi^2(153) = 154.15$, $p = .459$, CFI $= 1.000$, TLI $= 1.000$, RMSEA $= .006$, SRMR $= .031$.

\OurParagraph{Control's effects on Satisfaction and Trust.} 
Control did not significantly predict Agency ($b = .091$, $\beta = .041$, $p = .622$), leaving H1 unsupported. Control showed a significant \textit{negative} direct effect on Transparency ($b = -.551$, $\beta = -.192$, $p = .009$). 
Control's total effect on Satisfaction was negative and marginal ($b = -.445$, $\beta = -.153$, $p = .078$), driven by a marginal negative indirect path through Agency and Transparency ($b = -.342$, $\beta = -.118$, $p = .055$) and a non-significant direct effect. Control's indirect effect on Trust was similarly negative and marginal ($b = -.295$, $\beta = -.110$, $p = .058$). Both marginal effects were in the direction opposite to the hypothesized positive of control on Satisfaction and Trust; neither H3a nor H3b was supported.

\OurParagraph{Explanation on Satisfaction and Trust.} Explanation significantly predicted Agency ($b = .430$, $\beta = .194$, $p = .027$), which was not hypothesized a priori but is theoretically plausible, since counterfactual explanations are actionable and users therefore perceive more agency. Explanation did not significantly affect Transparency (H2a; $b= .362$, $\beta = .126$, $p = .091$) directly, but did so indirectly via Agency ($b = .357$, $\beta = .124$, $p = .033$). The direct effect of Explanation on Satisfaction was significant and \textit{negative} ($b = -.378$, $\beta = -.130$, $p = .024$). The indirect effect of Explanation on Satisfaction through Agency and Transparency was significant and \textit{positive} ($b = .517$, $\beta = .178$, $p = .003$, 95\% CI $[0.179, 0.855]$; Table~\ref{tab:app-sem-indirect}). These two paths are opposite in sign and of comparable magnitude, so the total effect of Explanation on Satisfaction was non-significant ($b = .139$, $\beta = .048$, $p = .538$), showing no support for H4a that explanations increase Satisfaction. This is a classic inconsistent-mediation (suppression) pattern. Explanations appear to carry a direct cost to Satisfaction, which reflects some interface friction or cognitive load from engaging with an additional feature, that is offset by a benefit routed through improved Agency and Transparency. 
Explanation's indirect effect on Trust was similarly significant and positive ($b = .446$, $\beta = .167$, $p = .003$, 95\% CI $[0.148, 0.745]$), supporting H4b via indirect rather than a direct pathway.

\OurParagraph{Combining control and explanation.} The Explanation $\times$ Control interaction did not significantly predict Agency ($b = .483$, $\beta = .109$, $p = .178$; H5a not supported) or Transparency ($b = -.296$, $\beta = -.051$, $p = .492$; H5b not supported), nor did the interaction significantly predict Satisfaction or Trust indirectly, through Agency and Transparency ($\beta = .013$ and $\beta = .012$ respectively, both $p = .822$; Table~\ref{tab:app-sem-indirect}). The interaction did, however, significantly and negatively predict Satisfaction through a direct path ($b = -.652$, $\beta = -.112$, $p = .028$), independent of its non-significant effect on Agency and Transparency. Its total effect on Satisfaction remained non-significant ($b = -.577$, $\beta = -.099$, $p = .200$), as the direct path was partly offset by the small, non-significant, opposite-signed indirect component. The results show that pairing counterfactual explanations with control does not amplify the individual effects, consistent with the mixed results found in the literature on this topic.

\OurParagraph{The role of user engagement.} Participants with higher Warm-up engagement (number of articles selected during cold start) perceived higher Agency ($b = .281$, $\beta = .253$, $p = .003$) but not Transparency ($b = .028$, $\beta = .019$, $p = .764$) and somewhat more Satisfaction, though not significantly ($b = .143$, $\beta = .099$, $p = .099$). Engagement during task (feed refreshes plus history removals) was positively associated with Agency ($b = .252$, $\beta = .384$, $p = .003$). The Control $\times$ Engagement interaction suggests that this association is smaller in the control conditions, though it is not significant ($b = -.338$, $\beta = -.260$, $p = .054$). Engagement did not affect Transparency directly ($b = -.027$, $\beta= -.031$, $p = .802$), and the Control $\times$ Engagement interaction was not significant for Transparency ($b = -.301$, $\beta = -.179$, $p = .146$). The Explanation $\times$ Engagement interaction positively influenced Transparency ($b = .417$, $\beta = .237$, $p = .012$): Only with explanations, users with more engagement perceived higher transparency. The same interaction did not affect Agency ($b = .026$, $\beta = .019$, $p = .876$).

We explored the indirect effects of these interactions on Trust and Satisfaction via agency and transparency. The Control $\times$ Engagement interaction showed significant indirect effects on both Satisfaction ($b = -.417$, $\beta = -.246$, $p = .027$) and Trust ($b = -.360$, $\beta = -.230$, $p = .028$); the Explanation $\times$ Engagement interaction similarly showed significant effects on Satisfaction and Trust ($b = .315$, $\beta = .178$, $p = .022$; $b = .272$, $\beta = .166$, $p = .019$, respectively). Engagement thus appears to amplify each manipulation's existing indirect tendency in opposite directions. It strengthens Explanation's already-positive indirect benefit for Satisfaction and Trust, but deepens Control's already-negative indirect cost.

\OurParagraph{Time on Task.} \label{sec:time} 
In the analytic sample ($N=180$), mean task time was 295.8\,s ($SD=139.4$\,s; median 246.0\,s about 4.1 minutes) and mean total reading time was 192.9\,s ($SD=138.2$\,s; median 158.0\,s). As these reading and task times are relatively short, we conducted a post-hoc analysis to show if our results differ for those spending more or less time on the task.
We found no evidence that the time spent on the task moderated the effect of Explanation or Control on Agency, Transparency or Satisfaction (all interaction $p \geq .34$). Participants above ($n=90$) and at or below ($n = 90$) the median task time did not differ in Trust, Satisfaction, Transparency or Agency ($|d| \leq 0.22$, all $p \geq .15$), and the effects of Explanation and Control on these ratings did not differ between the two groups (all interaction $p \geq .18$). Participants at or below the median clicked more articles ($M =5.28$ vs.\ $3.57$), refreshed the feed more often ($M = 0.69$ vs.\ $0.07$), and read for less time (median 114.0\,s vs.\ 250.5\,s). Participants with shorter and longer sessions were about equally likely to open at least one explanation (76.0\% vs.\ 82.2\%, $p = .615$). Re-estimating the structural model after excluding the fastest quartile of participants or requiring minimum reading time also did not change the main pattern of results. Appendix~\ref{app:time} reports the full comparisons and path estimates.

\section{Conclusion and Discussion}
\label{section:conclusion}
We conducted a $2\times 2$ study of counterfactual explanations and reading-history control in \textit{NewsFlow}, a custom news recommender, combining survey measures with behavioral interaction data across a pilot ($N = 70$) and a main study ($N =258$). Our main question was whether the value of counterfactual explanations rests on the explanations themselves, or on their pairing with a concrete control mechanism such as the ability to edit one's reading history. This was reflected by our two research questions on whether these features improve user trust and satisfaction (\textbf{RQ1}) and whether combining both features produces stronger effects than either feature alone (\textbf{RQ2}).

\subsection{Explanation or Control or both?}
% subsection title is subject to change
Structural equation modeling showed that counterfactual explanations, not control, were associated with participants' sense of Agency, which in turn predicted perceived Transparency and, through it, both Trust and Satisfaction (\textbf{RQ1}). Given that counterfactual explanations are actionable, this is not surprising, as they show participants concretely what would need to change for the system to behave differently, while Control gives them the ability to act but without explaining what that action does.

But participants' own reasons for looking at explanations tell a different story. Participants were mostly curious about why an article was recommended, or wanted to check if it made sense and were not trying to influence future recommendations (Appendix~\ref{app:why-reasons}). Explanations seem to have worked mainly as a way to make sense of the system, not as a tool participants deliberately used to steer it, even though the explanations resulted in a stronger sense of Agency.

Control and explanation are moderated differently by the level of engagement. One reason for the marginal negative effect of the control by engagement interaction could be that participants who engaged heavily with the feed while relying on Control alone, without any explanation, may have experienced repeated refreshing and removing as an unproductive search rather than a useful form of control. Participants with did have access to Explanation, by contrast, could keep checking the "Why?" feature to make sense of a changing feed, so higher engagement translated into more transparency, as shown by the Engagement by Explanation interaction on Transparency.

Control also had a direct negative effect on Transparency. One possibility, which we cannot test without data, is that participants who could only remove articles had no clear feedback on how the system was responding, so it stayed a black box even as they acted on it. The Explanation by Control interaction on Transparency was not significant, so we cannot say that the explanations we offered offset this effect (\textbf{RQ2}).

The reasons given by participants for not removing articles support a mixed picture. Most often, people simply felt satisfied with their recommendations already, meaning not using the removal control was a real choice rather than confusion. But a fair number also said they had not noticed the feature or found the button unclear. For at least some participants, Control's weak and negative effects likely reflect friction in using the feature and not a deliberate decision to ignore it (Appendix~\ref{app:why-reasons}). This behavior possibly points to a discoverability problem, where the feature may have lacked clear signifiers or perceivable cues that indicate where and how an action can be taken~\cite{norman_design_2013}.

\subsection{Costs of Explanations}
The direct negative effect of Explanation on Satisfaction showed that explanations carried a direct cost to Satisfaction (\textbf{RQ1}). The interaction between Explanation and Control added a further direct negative effect, although its total effect was not significant (\textbf{RQ2}). This is because the direct cost to Satisfaction was offset by the indirect route through the mediators. Explanations increased Agency, which strongly predicted Transparency, which strongly predicted Satisfaction. So, Explanation's effect on Satisfaction showed both a direct cost and an indirect benefit, and those two effects cancel out, leaving no overall effect in this study. It does however reveal a promising mechanism through which counterfactual explanations are providing value in cases where users really need them. They provide Agency, which increases Transparency, and through Transparency they can result in higher Satisfaction and Trust. 

This effect was unexpected and also different from the results of the pilot. We see recommendation quality as one plausible driver of this difference. The pilot's recommender ran on the American-based MIND news dataset from 2019, which was presented to a largely European sample and lacked diversity in the recommendations that were later added to the main study. This made its feed noticeably more repetitive and narrowly focused on whichever topics a participant happened to engage with early on. By contrast, the main study drew on more recent UK-based news matched to a UK-recruited user sample, with the diversity constraint in place, producing a stronger, more relevant baseline. Because there was more than one change between the two studies, we cannot isolate their individual impact on the results. Therefore, explanation and control features may have added more value in the pilot, compared with a better-matched baseline setting in the main study where our SEM results showed a direct cost to Satisfaction.

This is consistent with prior work in the movie domain suggesting that users are more likely to seek out explanations precisely when they are dissatisfied with the recommended items \citet{Tran2021Do}, rather than as a routine or welcome part of a positive experience. Therefore, the direct negative association between Explanation and Satisfaction may be reflected by this dissatisfaction, and not caused by the explanation itself. 

Whether explanations are experienced as a positive additional feature or mainly as a response to unsatisfying recommendations may therefore depend on the conditions under which they are offered.
One condition that could be studied is to manipulate how satisfied users already are with their recommendations, and observe how this changes their interaction with explanations. The open feedback points in a similar direction, which is that participants rarely mentioned the explanation or control features directly. The most common complaint was that recommendations felt repetitive or too narrow, not anything to do with the interactive features (Appendix~\ref{app:open-feedback}). This suggests satisfaction depended more on how good the underlying recommendations felt than on whether an explanation or control mechanism was present.

\subsection{Summary of Findings}
Together, these findings suggest that counterfactual explanations, more than control, were associated with Agency and, through it, Transparency, Trust, and Satisfaction in our news recommender system. 

To answer \textbf{RQ1}, counterfactual explanations improved Trust only indirectly, through Agency and Transparency, and did not improve Satisfaction overall, because this indirect benefit was offset by a direct cost. Reading-history control showed no detectable benefit for either Trust or Satisfaction. 

Regarding \textbf{RQ2}, we found no evidence that combining the two features produced stronger effects than either feature alone. Pairing control with explanations did not amplify their effects on the mediators, and the combination was instead directly and negatively associated with Satisfaction, although its total effect was not significant.

However, with the differences between our pilot and main study, our results also suggest that an interactive feature may pay off mainly when the underlying recommendations are less relevant to the user. We hope this work motivates further study of how recommendation quality and longer-term use shape the value of counterfactual explanations and control mechanisms in practice.

\subsection{Design Implications}
Our findings suggest several concrete guidelines for designers of news recommender interfaces.

\textbf{Do not only frame control as deleting history.} In our study, 19.8\% of participants asked why they would want to remove something they had clicked on. Removing a past click makes sense after an accidental click, however, most clicks in our study were deliberate, stating their preferences which a user might not want to revoke. Designers could instead offer topic-level controls such as ``\textit{show less of this topic}'', and keep history removal for correcting mistakes.

\textbf{When combining counterfactual explanations with control.} Counterfactual explanations tell users which article in their history caused a recommendation, but they do not inherently let them act on that information. If both control and counterfactual features are implemented, to minimize cognitive load, the explanation should carry the action directly. For instance, with a ``\textit{remove from history}'' button next to the article it names (see Figure~\ref{fig:main-explanation-control}), which links the explanation to a concrete step. Although we found no evidence that pairing the features adds value on its own in our main study, the pilot study did show positive results when the features were combined.

\textbf{Explanations are valued when recommendations are not-optimal.} Although we do not have direct evidence of this, the stark difference in results between the pilot and the main study hinted that recommendation quality, which included more diverse and relevant news, changed how people valued the explanation features. Therefore, explanations might not seem necessary, but when the system fails, if they are not present, users may be left wondering why.

\subsection{Limitations and Future Work}
Our study has several limitations worth noting. The news articles we used were historical rather than live, which may have made some recommendations feel less relevant or timely than they would in a real deployment. Moreover, the reading task was kept fairly simple, which likely shaped how participants engaged with the explanation and control features. Interface design choices also likely played a role in the outcomes of this work. For instance, other forms of user control could have been explored. A more in-depth qualitative feedback loops could have ensured a better design.

We envision several ways to build on top of this work. A useful next step would be to more directly compare counterfactual explanations against other explanation types, such as feature-attribution or example-based explanations, to see whether the effects we found are specific to counterfactuals or more general. Another important direction is to implement a longer-term deployment on a live platform like \textit{Informfully}~\cite{Heitz2026Informfully} or \textit{POPROX}~\cite{Burke2025Conducting,EkstrandMichaelD2025WNRR}. This would help make for a more realistic setting, since real news reading happens over weeks and months rather than a single session, and the effects of transparency and control on trust may only show up over that longer timescale. Another direction worth exploring would be to investigate whether conversational explanations using LLMs have similar effects. Finally, the gap between our pilot and main study results suggest that the effects of explanations and control features may depend on the quality of the underlying recommendations. If these features only help users when the recommendation quality is bad, it changes when and where they are worth building in a user interface.

\begin{acks}
We thank all who participated in both the pilot and main study for their time. We are also grateful to everyone who gave their advice during this research.
This research was (partially) supported by the Responsible Media Lab (REM Lab), part of the ROBUST programme funded by the Dutch Research Council (NWO), under project number KICH3.LTP.20.006.
Views and opinions expressed are those of the author(s) only and do not necessarily reflect those of their respective employers, funders and/or granting authorities.
\end{acks}

\section*{Generative AI Usage Disclosure}
As mentioned in the study design section, we used Claude Haiku 4.5 to fill missing news article text. Moreover, Claude Sonnet 5 was used for improving sentence grammar and clarity. All study design, data collection and final analyses were conducted by the authors. The authors reviewed all AI-generated content and take full responsibility for the final manuscript.
\bibliographystyle{ACM-Reference-Format}
\bibliography{refs}

\clearpage

\appendix
\onecolumn

\section{Appendix}

% ADD EXTRAS HERE

\subsection{Survey Items: Full Wording and Response Options}
\label{app:survey-items}

The items below show the wording and response options used in the pilot and main study. Items are marked as \textit{Identical}, \textit{Main study only}, or \textit{Pilot only}. Where the response scale differed between studies, both versions are shown

\subsubsection{Pre-Task Items}

\paragraph{Demographics \hfill \textnormal{\textit{[Identical]}}}

\textbf{Age.} "What is your age?"

\textit{Response format:} Numeric entry in years, restricted to the range 18--99.

\textbf{Gender.} "What is your gender?"

\begin{itemize}
    \item Male
    \item Female
    \item Non-binary
    \item Other (please specify)
    \item Prefer not to say
\end{itemize}

\textbf{Education.} "What is your highest level of education? (EQF level)"

\begin{itemize}
    \item Primary education (e.g., primary school)
    \item Lower secondary education (e.g., VMBO, GCSE)
    \item Upper secondary education (e.g., HAVO, VWO, A-levels, MBO 2/3)
    \item Post-secondary / vocational (e.g., MBO 4)
    \item Short-cycle higher education (e.g., HBO associate degree)
    \item Bachelor's degree (e.g., HBO, WO Bachelor, BSc, BA)
    \item Master's degree (e.g., WO Master, MSc, MA)
    \item Doctoral degree (PhD)
\end{itemize}

\textbf{News frequency.} "How often do you read or follow the news?"

\begin{itemize}
    \item Daily
    \item Several times a week
    \item Once a week
    \item Rarely
    \item Never
\end{itemize}

\textbf{Recommender-system familiarity.} "How familiar are you with how news recommender systems work?"

\textit{Response scale:} 7-point scale ranging from \textit{Not familiar at all} to \textit{Extremely familiar}, with intermediate anchors \textit{Slightly}, \textit{Somewhat}, \textit{Moderately}, \textit{Quite}, and \textit{Very familiar}.

\textbf{English comfort.} "How comfortable are you reading news in English?"

\textit{Response scale:} 7-point scale ranging from \textit{Not comfortable at all} to \textit{Extremely comfortable}, with intermediate anchors \textit{Slightly}, \textit{Somewhat}, \textit{Moderately}, \textit{Quite}, and \textit{Very comfortable}.

\paragraph{Attitude Toward AI-Personalized Content (AACR) \hfill \textnormal{\textit{[Main study only]}}}

\textit{Adapted from \citet{SMIT201415} and \citet{Thurman19970}, as employed by \citet{Starke02012025}.}

Participants were presented with the prompt: "To what extent do you agree with the statements below?" Responses were recorded on a 5-point scale with endpoints labeled 1 (\textit{Do not agree at all}) and 5 (\textit{Fully agree}).

\begin{enumerate}
    \item I like it when social media platforms show me content adjusted to my interests and online behavior by AI.
    \item Automatic recommendations by AI are a good way to find content on social media platforms I would not have found otherwise.
    \item Automatic recommendations by AI are a good way to follow what goes on in society.
\end{enumerate}

\subsubsection{Post-Task Items}

Unless otherwise stated, all post-task scales used a 7-point Likert response format.

\paragraph{Trust \hfill \textnormal{\textit{[Identical]}}}

\textit{Adapted from \citet{Jian01032000}.}

\textit{Response scale:} 1 (\textit{Not at all}) to 7 (\textit{Extremely}).

\begin{enumerate}
    \item I am confident in this news recommender.
    \item This news recommender is dependable.
    \item This news recommender is reliable.
    \item This news recommender has integrity.
\end{enumerate}

\paragraph{Satisfaction \hfill \textnormal{\textit{[Identical]}}}

\textit{Adapted from \citet{knijnenburg2012explaining} and \citet{PuSatisfaction}.}

\textit{Response scale:} 1 (\textit{Strongly disagree}) to 7 (\textit{Strongly agree}).

\begin{enumerate}
    \item This news recommender was useful to me.
    \item Overall, I am satisfied with this news recommender.
    \item I would use this news recommender again.
    \item Using this news recommender was a pleasant experience.
\end{enumerate}

\paragraph{Perceived Transparency \hfill \textnormal{\textit{[Identical]}}}

\textit{Researcher-developed items.}

\textit{Response scale:} 1 (\textit{Strongly disagree}) to 7 (\textit{Strongly agree}).

\begin{enumerate}
    \item I understood why the articles were recommended to me.
    \item The recommender provided enough information for me to understand its suggestions.
    \item The recommendation process was transparent to me.
\end{enumerate}

\paragraph{Perceived Agency \hfill \textnormal{\textit{[Identical]}}}

\textit{Researcher-developed items, informed by prior work on perceived control in recommender systems, particularly the control constructs of \citet{knijnenburg2012explaining} and \citet{tsai2021effects}.}
% and \citet{tsai2001}.
\textit{Response scale:} 1 (\textit{Strongly disagree}) to 7 (\textit{Strongly agree}).

\begin{enumerate}
    \item During browsing, I had a say in what the recommender showed me.
    \item I steered the recommendations toward my interests.
    \item My actions changed what appeared in my feed.
    \item I knew how to deliberately change what the recommender showed me.
\end{enumerate}

\paragraph{Perceived Personalization \hfill \textnormal{\textit{[Identical]}}}

\textit{Adapted from \citet{knijnenburg2012explaining} and \citet{komiakandbenbasatPersonalization}.}

\textit{Response scale:} 1 (\textit{Strongly disagree}) to 7 (\textit{Strongly agree}).

\begin{enumerate}
    \item The recommended articles fitted my preferences.
    \item Each of the recommended articles was relevant to my interests.
    \item The recommended articles matched what I was looking for.
    \item This recommender understands my news interests.
    \item This recommender knows what kind of news I want.
\end{enumerate}

\paragraph{Attention Checks \hfill \textnormal{\textit{[Identical]}}}

The attention checks were embedded at fixed relative positions within their respective randomized item blocks.

\begin{itemize}
    \item[\textbf{ATT1:}] "Please select 4 for this item." \\
    \textit{Correct response:} 4.
    \item[\textbf{ATT2:}] "For this question, please select Strongly disagree." \\
    \textit{Correct response:} 1.
\end{itemize}

\paragraph{Manipulation Checks \hfill \textnormal{\textit{[Identical]}}}

\begin{itemize}
    \item[\textbf{MC1:}] "During the browsing phase, I saw explanations for why articles were recommended to me." \\
    \textit{Response options:} Yes / No / Not sure.
    \item[\textbf{MC2:}] "During the browsing phase, I removed one or more articles from my reading history." \\
    \textit{Response options:} Yes / No.
    \item[\textbf{MC3:}] "The initial topic selection affected what I saw in my feed." \\
    \textit{Response scale:} 7-point Likert scale, 1 (\textit{Strongly disagree}) to 7 (\textit{Strongly agree}). \\
    \textit{Analytical role:} Control variable.
\end{itemize}

\paragraph{Comprehension Checks \hfill \textnormal{\textit{[Identical]}}}

\textbf{COMP-E (Conditions B, D only).} "According to the explanation, removing a history item would most likely:"

\begin{itemize}
    \item[A.] Have no effect
    \item[B.] Change future recommendations related to that item \textit{(correct)}
    \item[C.] Delete the recommended article
    \item[D.] Change the website layout
\end{itemize}

\textbf{COMP-C (Conditions C, D only).} "According to the system, removing an article from your reading history would most likely:"

\begin{itemize}
    \item[A.] Delete the article permanently from the website
    \item[B.] Change the recommendations you see in your feed \textit{(correct)}
    \item[C.] Send feedback to the news editors
    \item[D.] Have no effect on your recommendations
\end{itemize}

\paragraph{Branching Reason Items \hfill \textnormal{\textit{[Main study only]}}}

All responses to the branching reason items were optional. These items were not present in the pilot, where engagement was assessed only through MC1/MC2 and objective behavioral logs.

\textbf{If MC1 = "Yes" (Conditions B, D).} "You indicated you saw explanations. Please indicate why you looked at them (optional). Select all that apply."

\begin{itemize}
    \item I was curious about why articles were being recommended to me
    \item I wanted to see if I could influence my future recommendations
    \item I wanted to check whether the recommendation made sense to me
    \item I was suspicious about why a particular article was being shown to me
    \item No particular reason
    \item Other (please specify)
\end{itemize}

\textbf{If MC1 = "No" or "Not sure" (Conditions B, D).} "You indicated you did not see explanations, or were not sure. Please indicate why (optional). Select all that apply."

\begin{itemize}
    \item I trusted the recommendations and didn't feel I needed an explanation
    \item I didn't notice this feature was available
    \item I didn't think it would be useful to me
    \item The button didn't seem clear or obvious to me
    \item I assumed the explanation wouldn't be very informative
    \item It seemed like it would take too much time or effort
    \item I was mainly focused on reading the articles themselves
    \item I was in a hurry to finish the task
    \item I forgot the feature was there
    \item No particular reason
    \item Other (please specify)
\end{itemize}

\textbf{If MC2 = "Yes" (Conditions C, D).} "You indicated you removed one or more articles. Please indicate why (optional). Select all that apply."

\begin{itemize}
    \item I wanted to see if it would change my recommendations
    \item I wanted more control over what I was being shown
    \item An article I had picked earlier no longer felt relevant
    \item I clicked it out of curiosity, to see what would happen
    \item I no longer wanted that topic recommended to me
    \item I regretted one of my choices from the warm-up step
    \item No particular reason
    \item Other (please specify)
\end{itemize}

\textbf{If MC2 = "No" (Conditions C, D).} "You indicated you did not remove any articles. Please indicate why (optional). Select all that apply."

\begin{itemize}
    \item I wasn't sure why I would want to remove something I had already picked myself
    \item I was satisfied with my recommendations as they were
    \item I didn't want to undo a choice I'd already made
    \item I was worried removing something might make my recommendations worse
    \item I didn't notice this feature was available
    \item I didn't think it would be useful to me
    \item The button didn't seem clear or obvious to me
    \item It seemed like it would take too much time or effort
    \item I was mainly focused on reading the articles themselves
    \item I forgot the feature was there
    \item No particular reason
    \item Other (please specify)
\end{itemize}

\paragraph{Prior Recommender-Control Experience \hfill \textnormal{\textit{[Identical]}}}

"Have you ever actively changed what a platform recommends to you? For example: removing a video from your YouTube watch history, telling Netflix you are not interested in a show, disliking a Spotify song to stop seeing similar ones, or adjusting your preference settings on a news app."

\begin{itemize}
    \item Yes, I do this regularly
    \item Yes, I have done this a few times
    \item No, I have never done this
    \item I was not aware this was possible
\end{itemize}

\paragraph{Reading Habits \hfill \textnormal{\textit{[Identical]}}}

\textbf{Reading style.} "How would you describe your news reading style (in general, not just during this study)?"

\begin{itemize}
    \item I read quickly: headlines and abstracts only
    \item I read deeply: full articles on topics I care about
    \item I browse broadly: a bit of everything
    \item I mix depending on the topic or my mood
\end{itemize}

\textbf{News type preference.} "What type of news content do you prefer most?"

\begin{itemize}
    \item Mostly breaking news and current events
    \item Mostly analysis, opinion and commentary
    \item Mostly features, investigations and longer reads
    \item No strong preference
\end{itemize}

\textbf{Personalization importance.} "How important is it that news recommendations match your interests closely?"

\textit{Response scale:} 7-point Likert scale, 1 (\textit{Not important at all}) to 7 (\textit{Extremely important}).

\paragraph{Need for Cognition \hfill \textnormal{\textit{[Identical]}}}

\textit{Researcher-written items developed with reference to the Need for Cognition construct described by \citet{Cacioppo01061984}.}

\textit{Response scale:} 1 (\textit{Strongly disagree}) to 7 (\textit{Strongly agree}).

\begin{enumerate}
    \item I enjoy thinking in depth about complex problems.
    \item I prefer simple explanations over detailed ones. \textit{(reverse-scored)}
\end{enumerate}

\paragraph{Open Feedback \hfill \textnormal{\textit{[Identical]}}}

"Is there anything you would like to tell us about your experience with the news recommender?"

\textit{Response format:} Optional free-text response.

%\newpage
\subsection{Additional Statistics}
%\subsubsection{Behavioral Descriptives by Condition}
\label{app:behavioral-data}
 
\begin{table}[!htbp]
\centering
\caption{Behavioral Descriptives by Condition ($N = 258$)}
\label{tab:app-behavioral-data}
\small
\begin{tabular}{lcccccccc}
\toprule
& \multicolumn{2}{c}{A (Baseline)} & \multicolumn{2}{c}{B (Explanation)} & \multicolumn{2}{c}{C (Control)} & \multicolumn{2}{c}{D (Both)} \\
\cmidrule(lr){2-3} \cmidrule(lr){4-5} \cmidrule(lr){6-7} \cmidrule(lr){8-9}
Variable & $M$ & $SD$ & $M$ & $SD$ & $M$ & $SD$ & $M$ & $SD$ \\
\midrule
Task time (s) & 295.31 & 153.33 & 267.03 & 111.98 & 342.81 & 208.47 & 295.64 & 136.50 \\
Total dwell time (s) & 0.00 & 0.00 & 2.45 & 7.74 & 0.00 & 0.00 & 3.66 & 13.76 \\
Mean dwell per exp.\ (s) & 0.00 & 0.00 & 1.76 & 6.12 & 0.00 & 0.00 & 3.15 & 13.48 \\
Articles seen (feed) & 21.15 & 13.80 & 20.88 & 12.88 & 23.16 & 14.97 & 20.73 & 18.22 \\
Unique articles seen & 21.15 & 13.80 & 20.88 & 12.88 & 23.16 & 14.97 & 20.73 & 18.22 \\
Article clicks & 4.58 & 2.63 & 4.66 & 2.86 & 4.24 & 2.04 & 4.34 & 2.42 \\
Unique articles clicked & 4.43 & 2.60 & 4.45 & 2.67 & 4.11 & 1.93 & 4.22 & 2.39 \\
Explanation views & 0.00 & 0.00 & 1.61 & 1.65 & 0.00 & 0.00 & 1.67 & 2.54 \\
Explanations closed & 0.00 & 0.00 & 0.39 & 0.97 & 0.00 & 0.00 & 0.30 & 0.73 \\
History removals & 0.00 & 0.00 & 0.00 & 0.00 & 0.37 & 0.89 & 0.72 & 1.71 \\
History restores & 0.00 & 0.00 & 0.00 & 0.00 & 0.00 & 0.00 & 0.00 & 0.00 \\
Feed refreshes & 0.40 & 1.10 & 0.37 & 1.03 & 0.47 & 0.84 & 0.48 & 1.25 \\
CF link clicks & 0.00 & 0.00 & 0.10 & 0.35 & 0.00 & 0.00 & 0.03 & 0.18 \\
Mean click rank & 6.44 & 4.33 & 7.49 & 6.06 & 9.05 & 9.22 & 7.51 & 7.98 \\
First click rank & 3.51 & 3.04 & 3.94 & 5.05 & 4.15 & 5.55 & 3.42 & 3.78 \\
Max click rank & 10.82 & 7.71 & 12.75 & 9.06 & 15.13 & 13.98 & 13.75 & 15.62 \\
\% clicks in top 3 & 0.38 & 0.29 & 0.33 & 0.24 & 0.36 & 0.28 & 0.38 & 0.28 \\
\% clicks in top 5 & 0.55 & 0.34 & 0.51 & 0.29 & 0.46 & 0.31 & 0.58 & 0.28 \\
Warm-up articles selected & 14.46 & 5.91 & 12.90 & 3.47 & 14.40 & 5.72 & 13.39 & 6.78 \\
Warm-up refreshes & 0.14 & 0.46 & 0.24 & 0.76 & 0.29 & 0.71 & 0.14 & 0.53 \\
Warm-up articles shown & 56.92 & 23.18 & 61.94 & 38.03 & 64.52 & 35.51 & 57.14 & 26.73 \\
\bottomrule
\end{tabular}
\vspace{0.5em}
\begin{minipage}{0.95\linewidth}
\footnotesize
\textit{Note.} A = Baseline, B = Explanation, C = Control, D = Both. Explanation-related variables (total/mean dwell time, explanation views, explanations closed, CF link clicks) are structurally zero for conditions A and C, where the explanation feature was not available. History removals and restores are structurally zero for conditions A and B, where the reading-history control feature was not available. Sample sizes per condition: A = 65, B = 67, C = 62, D = 64 (Warm-up articles shown: D $n = 63$ due to one missing value).
\end{minipage}
\end{table}
%\FloatBarrier

\begin{table}[!htbp]
\centering
\caption{Pilot Study Randomization Balance Checks}
\label{tab:app-pilot-balance}
\begin{tabular}{lccc}
\toprule
Variable & $F$ & $p$ & Balanced \\
\midrule
Age & 1.14 & .338 & OK \\
Education (numeric) & 0.29 & .830 & OK \\
News frequency & 0.86 & .468 & OK \\
Recommender-system familiarity & 0.61 & .613 & OK \\
English comfort & 0.93 & .433 & OK \\
Personalization importance & 1.35 & .267 & OK \\
Prior RS control experience & 1.70 & .175 & OK \\
Need for Cognition & 2.29 & .086 & Marginal \\
Warm-up topics selected & 0.13 & .941 & OK \\
Warm-up articles selected & 0.16 & .926 & OK \\
MC3 (warm-up diagnostic) & 2.09 & .110 & OK \\
\bottomrule
\end{tabular}
\vspace{0.5em}
\begin{minipage}{0.85\linewidth}
\footnotesize
\textit{Note.} All tests are one-way ANOVAs across the four conditions ($df = 3, 66$). Gender ($\chi^2(3) = 0.08$, $p = .994$), reading style ($\chi^2(9) = 15.07$, $p = .089$), and news type preference ($\chi^2(9) = 8.00$, $p = .534$) were tested via chi-square and are not included in this table.
\end{minipage}
\end{table}
%\FloatBarrier
\newpage
\subsection{Stated Reasons for Feature (Dis)engagement}
\label{app:why-reasons}
Optional branching items asked participants to select their reasons for (not) viewing explanations or (not) removing articles from a fixed-choice checklist, with an optional free-text "Other" field (Section~\ref{app:survey-items}). Response rates by branch are reported in Table~\ref{tab:app-why-response}; full reason distributions are reported in Tables~\ref{tab:app-why-explanation} and~\ref{tab:app-why-control}.
 
\begin{table}[!htbp]
\centering
\caption{Response Rates for Branching Reason Items}
\label{tab:app-why-response}
\begin{tabular}{lccc}
\toprule
Branch & Eligible & Responded & \% Responded \\
\midrule
\multicolumn{4}{l}{\textit{whyExplanation}} \\
\quad Did not see / unsure (MC1 = no/notsure) & 35 & 35 & 100.0\% \\
\quad Saw explanations (MC1 = yes) & 96 & 96 & 100.0\% \\
\multicolumn{4}{l}{\textit{whyControl}} \\
\quad Did not remove (MC2 = no) & 98 & 96 & 98.0\% \\
\quad Removed articles (MC2 = yes) & 28 & 28 & 100.0\% \\
\bottomrule
\end{tabular}
\vspace{0.5em}
\begin{minipage}{0.95\linewidth}
\footnotesize
\textit{Note.} \textit{whyExplanation} was shown to conditions B and D (explanation feature available). \textit{whyControl} was shown to conditions C and D (reading-history control available). Both items were optional.
\end{minipage}
\end{table}
 
\begin{table}[!htbp]
\centering
\caption{Reasons for Explanation Viewing / Non-viewing}
\label{tab:app-why-explanation}
\small
\begin{tabular}{lcc}
\toprule
Reason & $n$ & \% \\
\midrule
\multicolumn{3}{l}{\textit{Saw explanations (MC1 = yes), $n = 96$}} \\
I was curious about why articles were being recommended to me & 71 & 74.0\% \\
I wanted to check whether the recommendation made sense to me & 51 & 53.1\% \\
I wanted to see if I could influence my future recommendations & 21 & 21.9\% \\
I was suspicious about why a particular article was being shown to me & 12 & 12.5\% \\
No particular reason & 9 & 9.4\% \\
Other & 1 & 1.0\% \\
\addlinespace
\multicolumn{3}{l}{\textit{Did not see / unsure (MC1 = no/notsure), $n = 35$}} \\
I was mainly focused on reading the articles themselves & 18 & 51.4\% \\
I didn't notice this feature was available & 17 & 48.6\% \\
I trusted the recommendations and didn't feel I needed an explanation & 16 & 45.7\% \\
The button didn't seem clear or obvious to me & 10 & 28.6\% \\
I forgot the feature was there & 4 & 11.4\% \\
I didn't think it would be useful to me & 4 & 11.4\% \\
I assumed the explanation wouldn't be very informative & 2 & 5.7\% \\
No particular reason & 2 & 5.7\% \\
It seemed like it would take too much time or effort & 2 & 5.7\% \\
Other & 1 & 2.9\% \\
\bottomrule
\end{tabular}
\vspace{0.5em}
\begin{minipage}{0.95\linewidth}
\footnotesize
\textit{Note.} Percentages are of respondents within each branch and do not sum to 100\%, since this was a multi-select item. Two respondents in the "Did not see / unsure" branch answered in Japanese; their responses are grouped here with the corresponding English-language options (\textit{I was mainly focused on reading the articles themselves}; \textit{I didn't notice this feature was available}) based on matching underlying response codes.
\end{minipage}
\end{table}
%\FloatBarrier
 
\noindent\textit{Free-text elaboration for "Other" (Table~\ref{tab:app-why-explanation}):}
\begin{itemize}
\item[] \textit{Saw explanations, condition D:} "Interested in topic. However, the article on Sam Altman was out-of-date."
\item[] \textit{Did not see explanations / unsure, condition D:} "when i clicked, nothing came up."
\end{itemize}
 
\begin{table}[!htbp]
\centering
\caption{Reasons for Article Removal / Non-removal}
\label{tab:app-why-control}
\small
\begin{tabular}{lcc}
\toprule
Reason & $n$ & \% \\
\midrule
\multicolumn{3}{l}{\textit{Removed articles (MC2 = yes), $n = 28$}} \\
I wanted to see if it would change my recommendations & 14 & 50.0\% \\
I wanted more control over what I was being shown & 11 & 39.3\% \\
I clicked it out of curiosity, to see what would happen & 9 & 32.1\% \\
An article I had picked earlier no longer felt relevant & 9 & 32.1\% \\
I no longer wanted that topic recommended to me & 9 & 32.1\% \\
\addlinespace
\multicolumn{3}{l}{\textit{Did not remove (MC2 = no), $n = 96$}} \\
I was satisfied with my recommendations as they were & 48 & 50.0\% \\
I was mainly focused on reading the articles themselves & 27 & 28.1\% \\
I wasn't sure why I would want to remove something I had already picked myself & 19 & 19.8\% \\
I didn't notice this feature was available & 15 & 15.6\% \\
I didn't think it would be useful to me & 15 & 15.6\% \\
The button didn't seem clear or obvious to me & 14 & 14.6\% \\
I didn't want to undo a choice I'd already made & 14 & 14.6\% \\
I was worried removing something might make my recommendations worse & 11 & 11.5\% \\
I forgot the feature was there & 6 & 6.2\% \\
No particular reason & 6 & 6.2\% \\
It seemed like it would take too much time or effort & 6 & 6.2\% \\
Other & 2 & 2.1\% \\
\bottomrule
\end{tabular}
\vspace{0.5em}
\begin{minipage}{0.95\linewidth}
\footnotesize
\textit{Note.} Percentages are of respondents within each branch and do not sum to 100\%, since this was a multi-select item.
\end{minipage}
\end{table}
%\FloatBarrier
 
\noindent\textit{Free-text elaboration for "Other" (Table~\ref{tab:app-why-control}):}
\begin{itemize}
\item[] \textit{Did not remove articles, condition D:} "For some news, I only read the headline and do not want to go into details. But I would still want to keep them in my preference."
\item[] \textit{Did not remove articles, condition D:} "in case wanted to read article again."
\end{itemize}

\subsubsection{Open Feedback}
\label{app:open-feedback}
 
The optional open feedback item ("Is there anything you would like to tell us about your experience with the news recommender?") was answered by 64 of 258 participants (24.8\%), with response rates declining slightly across conditions (Table~\ref{tab:app-feedback-response}). Given the volume of responses, feedback was thematically coded rather than reproduced in full; the complete set of responses is retained as supplementary data. Table~\ref{tab:app-feedback-themes} reports theme frequencies with an illustrative quote per theme.
 
\begin{table}[!htbp]
\centering
\caption{Open Feedback Response Rate by Condition}
\label{tab:app-feedback-response}
\begin{tabular}{lcccc}
\toprule
Condition & $n$ & Responded & \% \\
\midrule
A (Baseline) & 65 & 19 & 29.2\% \\
B (Explanation) & 67 & 17 & 25.4\% \\
C (Control) & 62 & 14 & 22.6\% \\
D (Both) & 64 & 14 & 21.9\% \\
\midrule
Total & 258 & 64 & 24.8\% \\
\bottomrule
\end{tabular}
\end{table}
 
\begin{table}[!htbp]
\centering
\caption{Thematic Coding of Open Feedback}
\label{tab:app-feedback-themes}
\small
\begin{tabular}{lccp{7.5cm}}
\toprule
Theme & $n$ & \% & Illustrative quote \\
\midrule
General positive, no specifics & 22 & 34.4\% & "The experience was smooth and straightforward. Everything was easy to follow and the task with the news recommender was engaging, thank you" (A) \\
No substantive comment & 22 & 34.4\% & "No other comments or observations" (A) \\
Recommendations felt repetitive or too narrow & 9 & 14.1\% & "I found that even though I had selected football, UK news and politics, I did not see much football news and it was not on any of the tabs above... 90\% of the articles were about politics" (B) \\
Explicit mention of explanation or control features & 4 & 6.3\% & "I removed the item that I chose originally... I'm a recovering alcoholic so I tend to remove things from my feed with alcohol to try and reset my algorithm so I don't have to see that all of the time" (D) \\
Desire for more balanced or opposing viewpoints & 2 & 3.1\% & "[I]t is... important to see opposing views on a somewhat regular basis for balance and understanding" (A) \\
Technical or UI issues & 2 & 3.1\% & "[S]ome of the news articles were empty so I couldn't read them" (A) \\
Feature suggestion & 1 & 1.6\% & "I would be more influenced by the recommendation if it provides analysis on the subjective (like emotion) of the article" (C) \\
Skepticism about value over existing feeds & 1 & 1.6\% & "I can see it works but genuinely can't see the improvement over a news feed that displays based on keywords chosen in account settings" (B) \\
Study-design feedback & 1 & 1.6\% & "I would have liked to play around with the recommender a bit more but I was running out of time" (C) \\
\bottomrule
\end{tabular}
\vspace{0.5em}
\begin{minipage}{0.95\linewidth}
\footnotesize
\textit{Note.} Percentages are of the 64 respondents who provided feedback, not of the full sample ($N = 258$). Some responses touched on more than one theme; each is coded here under its most salient theme. Quotes lightly reformatted for capitalization only; wording is otherwise verbatim.
\end{minipage}
\end{table}
%\FloatBarrier

\clearpage
\subsection{Factor Loadings}
\label{app:factor-loadings}
 
\begin{table}[!htbp]
\centering
\caption{EFA Model Fit Comparison ($N = 242$)}
\label{tab:app-efa-fit}
\begin{tabular}{lccccccc}
\toprule
Model & $\chi^2$ & $df$ & RMSEA & 90\% CI & CFI & TLI & SRMR \\
\midrule
3-factor & 590.64 & 133 & .119 & [.110, .129] & .983 & .976 & .045 \\
4-factor & 346.18 & 116 & .091 & [.080, .102] & .992 & .986 & .033 \\
5-factor & 141.66 & 100 & .041 & [.024, .056] & .998 & .997 & .014 \\
\bottomrule
\end{tabular}
\vspace{0.5em}
\begin{minipage}{0.95\linewidth}
\footnotesize
\textit{Note.} All models were estimated using WLSMV with GEOMIN oblique rotation. The 3- and 4-factor models had significant overall $\chi^2$ tests at $p < .001$; the 5-factor model had $p = .004$.
\end{minipage}
\end{table}
 
\begin{table}[!htbp]
\centering
\caption{GEOMIN Rotated Loadings, 5-Factor Solution}
\label{tab:app-efa-loadings}
\small
\begin{tabular}{lccccc}
\toprule
Item & F1 (Trust) & F2 (Sat.) & F3 (Pers.) & F4 (Trans.) & F5 (Agency) \\
\midrule
TR1 & \textbf{.660*} & .304* & .051 & $-$.019 & .015 \\
TR2 & \textbf{.704*} & .115 & .089 & .076 & .006 \\
TR3 & \textbf{.782*} & .206 & $-$.001 & $-$.008 & .049 \\
TR4 & \textbf{.795*} & .004 & .022 & .103 & $-$.051 \\
SS1 & .051 & \textbf{.646*} & .246* & .049 & .022 \\
SS2 & .022 & \textbf{.862*} & .036 & .072* & $-$.051 \\
SS3 & .068 & \textbf{.918*} & $-$.005 & $-$.021 & .012 \\
SS4 & $-$.005 & \textbf{.797*} & .115 & .032 & .008 \\
T1 & $-$.057 & $-$.054 & .242* & \textbf{.781*} & .041 \\
T2 & .031 & .056 & .051 & \textbf{.797*} & .029 \\
T3 & .121 & .130 & $-$.065 & \textbf{.797*} & $-$.018 \\
A1 & $-$.011 & .301* & $-$.025 & .020 & \textbf{.615*} \\
A3 & .131 & .000 & .114 & .029 & \textbf{.666*} \\
A4 & .371* & $-$.078 & $-$.024 & $-$.008 & \textbf{.723*} \\
A2 & $-$.095 & .084 & \textbf{.439*} & .025 & \textbf{.478*} \\
PP1 & .023 & .075 & \textbf{.855*} & $-$.016 & .079* \\
PP2 & .150* & .026 & \textbf{.755*} & $-$.014 & $-$.009 \\
PP3 & .021 & .126* & \textbf{.820*} & $-$.018 & .009 \\
PP4 & .105 & $-$.103 & \textbf{.932*} & .083* & $-$.070* \\
PP5 & $-$.023 & .040 & \textbf{.948*} & $-$.001 & .009 \\
\bottomrule
\end{tabular}
\vspace{0.5em}
\begin{minipage}{0.95\linewidth}
\footnotesize
\textit{Note.} Bold values indicate the strongest theoretically intended loading for each item. $^{*}p < .05$. A2 showed similarly sized significant loadings on Factor 3 (Personalization) and Factor 5 (Agency) and was excluded from the Agency composite on this basis.
\end{minipage}
\end{table}
%\FloatBarrier
 
\subsection{Confirmatory Factor Analysis Tables}
\label{app:cfa-tables}
 
\begin{table}[!htbp]
\centering
\caption{CFA Model Fit ($N = 180$)}
\label{tab:app-cfa-fit}
\begin{tabular}{lcccccc}
\toprule
$\chi^2$ & $df$ & $p$ & RMSEA (90\% CI) & CFI & TLI & SRMR \\
\midrule
167.35 & 142 & .072 & .031 [.000, .049] & .999 & .998 & .022 \\
\bottomrule
\end{tabular}
\vspace{0.5em}
\begin{minipage}{0.95\linewidth}
\footnotesize
\textit{Note.} Model estimated using WLSMV with items treated as ordered categorical indicators. A2 was excluded from the Agency factor based on the EFA cross-loading result.
\end{minipage}
\end{table}

\begin{table}[!htbp]
\centering
\caption{CFA Factor Correlations}
\label{tab:app-cfa-correlations}
\begin{tabular}{lccccc}
\toprule
 & Trust & Sat. & Transp. & Agency & Pers. \\
\midrule
Trust & 1.000 & & & & \\
Satisfaction & .848 & 1.000 & & & \\
Transparency & .645 & .678 & 1.000 & & \\
Agency & .458 & .460 & .616 & 1.000 & \\
Personalization & .828 & \textbf{.875} & .656 & .438 & 1.000 \\
\bottomrule
\end{tabular}
\vspace{0.5em}
\begin{minipage}{0.85\linewidth}
\footnotesize
\textit{Note.} All correlations were significant at $p < .001$. The bolded correlation exceeds the .85 discriminant-validity heuristic.
\end{minipage}
\end{table}
 
\begin{table}[!htbp]
\centering
\caption{Standardized CFA Factor Loadings}
\label{tab:app-cfa-loadings}
\small
\begin{tabular}{llp{5cm}ccccc}
\toprule
Construct & Item & Wording & $\lambda$ & $SE$ & $R^2$ & $\alpha$ & AVE \\
\midrule
Trust & TR1 & I am confident in this news recommender. & .953 & .014 & .909 & \multirow{4}{*}{.933} & \multirow{4}{*}{.817} \\
 & TR2 & This news recommender is dependable. & .919 & .014 & .845 & & \\
 & TR3 & This news recommender is reliable. & .934 & .013 & .872 & & \\
 & TR4 & This news recommender has integrity. & .802 & .029 & .644 & & \\
Satisfaction & SS1 & This news recommender was useful to me. & .959 & .011 & .920 & \multirow{4}{*}{.946} & \multirow{4}{*}{.870} \\
 & SS2 & Overall, I am satisfied with this news recommender. & .937 & .015 & .877 & & \\
 & SS3 & I would use this news recommender again. & .931 & .013 & .867 & & \\
 & SS4 & Using this news recommender was a pleasant experience. & .904 & .015 & .818 & & \\
Transparency & T1 & I understood why the articles were recommended to me. & .869 & .027 & .755 & \multirow{3}{*}{.903} & \multirow{3}{*}{.790} \\
 & T2 & The recommender provided enough information for me to understand its suggestions. & .883 & .024 & .781 & & \\
 & T3 & The recommendation process was transparent to me. & .914 & .020 & .835 & & \\
Agency & A1 & During browsing, I had a say in what the recommender showed me. & .748 & .052 & .560 & \multirow{3}{*}{.770} & \multirow{3}{*}{.560} \\
 & A3 & My actions changed what appeared in my feed. & .751 & .048 & .564 & & \\
 & A4 & I knew how to deliberately change what the recommender showed me. & .745 & .051 & .556 & & \\
Personalization & PP1 & The recommended articles fitted my preferences. & .936 & .011 & .875 & \multirow{5}{*}{.957} & \multirow{5}{*}{.875} \\
 & PP2 & Each of the recommended articles was relevant to my interests. & .892 & .019 & .796 & & \\
 & PP3 & The recommended articles matched what I was looking for. & .936 & .011 & .877 & & \\
 & PP4 & This recommender understands my news interests. & .953 & .010 & .909 & & \\
 & PP5 & This recommender knows what kind of news I want. & .959 & .008 & .919 & & \\
\bottomrule
\end{tabular}
\vspace{0.5em}
\begin{minipage}{0.9\linewidth}
\footnotesize
\textit{Note.} $\lambda$ = standardized factor loading; all significant at $p < .001$. $\alpha$ = Cronbach's alpha; AVE = average variance extracted. Item A2 ("I steered the recommendations toward my interests") was excluded from the Agency composite based on a cross-loading identified in the EFA (Section~\ref{sec:sem}).
\end{minipage}
\end{table}

\clearpage
\subsection{Main Study Randomization Balance Checks}
\label{app:main-balance}
\begin{table}[!htbp]
\centering
\caption{Main Study Randomization Balance Checks}
\label{tab:app-main-balance}
\begin{tabular}{lccc}
\toprule
Variable & $F$ & $p$ & Balanced \\
\midrule
Age & 0.73 & .532 & OK \\
Education (numeric) & 1.57 & .196 & OK \\
Recommender-system familiarity & 0.40 & .754 & OK \\
English comfort & 0.25 & .864 & OK \\
Need for Cognition & 0.55 & .652 & OK \\
News frequency & 0.55 & .652 & OK \\
Personalization importance & 0.31 & .819 & OK \\
Attitude toward AI-personalized content (AACR) & 0.24 & .865 & OK \\
Warm-up diagnostic (MC3) & 0.95 & .417 & OK \\
Prior RS control experience & 1.54 & .206 & OK \\
Topics selected & 0.04 & .989 & OK \\
Warm-up articles selected & 1.24 & .294 & OK \\
Warm-up articles shown & 0.89 & .448 & OK \\
\bottomrule
\end{tabular}
\vspace{0.5em}
\begin{minipage}{0.85\linewidth}
\footnotesize
\textit{Note.} All tests are one-way ANOVAs across the four conditions ($df = 3, 254$). Gender ($\chi^2(6) = 4.99$, $p = .545$), reading style ($\chi^2(9) = 6.40$, $p = .699$), and news type preference ($\chi^2(9) = 12.61$, $p = .181$) were tested via chi-square and are not included in this table.
\end{minipage}
\end{table}

%\newpage
\subsection{Structural Equation Model: Full Estimates}
\label{app:sem-tables}

\begin{table}[!htbp]
\centering
\caption{Structural Model Path Estimates ($N = 180$)}
\label{tab:app-sem-paths}
\small
\begin{tabular}{llccccc}
\toprule
Outcome & Predictor & $b$ & $SE$ & $p$ & $\beta$ & sig. \\
\midrule
Agency & Explanation & 0.430 & 0.194 & .027 & .194 & * \\
Agency & Control & 0.091 & 0.184 & .622 & .041 & \\
Agency & Explanation $\times$ Control & 0.483 & 0.359 & .178 & .109 & \\
Agency & Engagement & 0.252 & 0.085 & .003 & .384 & ** \\
Agency & Control $\times$ Engagement & $-$0.338 & 0.176 & .054 & $-$.260 & . \\
Agency & Explanation $\times$ Engagement & 0.026 & 0.169 & .876 & .019 & \\
Agency & Warm-up (std.) & 0.281 & 0.095 & .003 & .253 & ** \\
\addlinespace
Transparency & Agency & 0.829 & 0.120 & $<$.001 & .641 & *** \\
Transparency & Explanation & 0.362 & 0.215 & .091 & .126 & . \\
Transparency & Control & $-$0.551 & 0.211 & .009 & $-$.192 & ** \\
Transparency & Explanation $\times$ Control & $-$0.296 & 0.431 & .492 & $-$.051 & \\
Transparency & Engagement & $-$0.027 & 0.107 & .802 & $-$.031 & \\
Transparency & Control $\times$ Engagement & $-$0.301 & 0.207 & .146 & $-$.179 & \\
Transparency & Explanation $\times$ Engagement & 0.417 & 0.165 & .012 & .237 & * \\
Transparency & Warm-up (std.) & 0.028 & 0.092 & .764 & .019 & \\
\addlinespace
Satisfaction & Transparency & 0.719 & 0.081 & $<$.001 & .710 & *** \\
Satisfaction & Explanation & $-$0.378 & 0.168 & .024 & $-$.130 & * \\
Satisfaction & Control & $-$0.103 & 0.178 & .563 & $-$.035 & \\
Satisfaction & Explanation $\times$ Control & $-$0.652 & 0.297 & .028 & $-$.112 & * \\
Satisfaction & Warm-up (std.) & 0.143 & 0.087 & .099 & .099 & . \\
\addlinespace
Trust & Transparency & 0.621 & 0.072 & $<$.001 & .666 & *** \\
\bottomrule
\end{tabular}
\vspace{0.5em}
\begin{minipage}{0.95\linewidth}
\footnotesize
\textit{Note.} Estimator: WLSMV. $\beta$ = standardized coefficient (std.all). Engagement = feed refreshes plus history removals, grand-mean centered. Warm-up = number of articles selected during the cold-start phase, standardized. Trust's only specified predictor is Transparency (no direct condition or covariate paths). $^{.}p<.10$. $^{*}p<.05$. $^{**}p<.01$. $^{***}p<.001$.
\end{minipage}
\end{table}
%\FloatBarrier

\begin{table}[!htbp]
\centering
\caption{Indirect and Total Effects on Satisfaction and Trust}
\label{tab:app-sem-indirect}
\small
\begin{tabular}{llcccccc}
\toprule
Outcome & Predictor & $b$ & $SE$ & $p$ & sig. & 95\% CI \\
\midrule
Satisfaction (indirect) & Explanation & 0.517 & 0.172 & .003 & ** & [0.179, 0.855] \\
Satisfaction (indirect) & Control & $-$0.342 & 0.178 & .055 & . & [$-$0.691, 0.007] \\
Satisfaction (indirect) & Explanation $\times$ Control & 0.075 & 0.332 & .822 & & [$-$0.576, 0.726] \\
Satisfaction (indirect) & Engagement & 0.131 & 0.095 & .167 & & [$-$0.055, 0.317] \\
Satisfaction (indirect) & Control $\times$ Engagement & $-$0.417 & 0.188 & .027 & * & [$-$0.786, $-$0.049] \\
Satisfaction (indirect) & Explanation $\times$ Engagement & 0.315 & 0.137 & .022 & * & [0.046, 0.585] \\
\addlinespace
Trust (indirect) & Explanation & 0.446 & 0.152 & .003 & ** & [0.148, 0.745] \\
Trust (indirect) & Control & $-$0.295 & 0.156 & .058 & . & [$-$0.601, 0.011] \\
Trust (indirect) & Explanation $\times$ Control & 0.065 & 0.287 & .822 & & [$-$0.497, 0.626] \\
Trust (indirect) & Engagement & 0.113 & 0.082 & .169 & & [$-$0.048, 0.274] \\
Trust (indirect) & Control $\times$ Engagement & $-$0.360 & 0.164 & .028 & * & [$-$0.683, $-$0.038] \\
Trust (indirect) & Explanation $\times$ Engagement & 0.272 & 0.116 & .019 & * & [0.045, 0.500] \\
\addlinespace
Satisfaction (total) & Explanation & 0.139 & 0.226 & .538 & & [$-$0.304, 0.582] \\
Satisfaction (total) & Control & $-$0.445 & 0.253 & .078 & . & [$-$0.941, 0.051] \\
Satisfaction (total) & Explanation $\times$ Control & $-$0.577 & 0.450 & .200 & & [$-$1.460, 0.305] \\
\bottomrule
\end{tabular}
\vspace{0.5em}
\begin{minipage}{0.95\linewidth}
\footnotesize
\textit{Note.} Indirect effects route through Agency and/or Transparency, as specified in the structural model. Trust has no direct condition paths, so its indirect effect equals its total effect for every predictor. Total effects on Satisfaction are reported only for Explanation, Control, and their interaction, since these are the only predictors with both a direct and an indirect path to Satisfaction; Engagement, Control $\times$ Engagement, and Explanation $\times$ Engagement have no direct path to Satisfaction, so their indirect effect (above) already equals their total effect. $^{.}p<.10$. $^{*}p<.05$. $^{**}p<.01$.
\end{minipage}
\end{table}
%\FloatBarrier

\subsection{Time on Task}
\label{app:time}
Table~\ref{tab:time} reports four key paths of the structural model re-estimated in subsamples defined by time on task (Section~\ref{sec:time}). Tables~\ref{tab:app-time-by-condition}--\ref{tab:app-time-behavior} compare time and behavior across conditions and between participants at or below and above the median task time, and Table~\ref{tab:app-time-moderation} reports tests of continuous moderation by task time.

The subsamples exclude the fastest quartile of task time ($n=138$) or require at least 30, 60 or 90\,s of article reading ($n = 171$, $n = 157$, $n = 143$). All fits were excellent (CFI $\geq .999$). Across these samples the path from Explanation to Agency ranged from $b= .399$ to $.656$ ($\beta = .182$ to $.284$; $p = .007$ to $.042$), and the path from Transparency to Satisfaction was unchanged ($b = .702$ to $.719$, $\beta = .675$ to $.715$, all $p < .001$). The direct effect of Explanation on Satisfaction remained negative ($b = -.352$ to $-.484$, $\beta = -.124$ to $-.173$; $p \leq .012$ in the reading-time samples and $p = .086$ when the fastest quartile was excluded). The path from Control to Transparency kept its sign in all samples ($b = -.334$ to $-.516$, $\beta = -.119$ to $-.175$) but varied in significance ($p = .017$ at 30\,s, $.035$ at 60\,s, $.100$ at 90\,s, and $.211$ when the fastest quartile was excluded).

\begin{table}[!htbp]
\centering
\caption{Key Structural Path Estimates in Time-Restricted Subsamples}
\label{tab:time}
\small
\begin{tabular}{llccccc}
\toprule
Outcome & Predictor & $b$ & $SE$ & $p$ & $\beta$ & sig. \\
\midrule
\multicolumn{7}{l}{\textit{Analytic sample ($n = 180$)}} \\
Agency & Explanation & 0.430 & 0.194 & .027 & .194 & * \\
Transparency & Control & $-$0.551 & 0.211 & .009 & $-$.192 & ** \\
Satisfaction & Explanation & $-$0.378 & 0.168 & .024 & $-$.130 & * \\
Satisfaction & Transparency & 0.719 & 0.081 & $<$.001 & .710 & *** \\
\addlinespace
\multicolumn{7}{l}{\textit{Task time $\geq$ 188\,s ($n = 138$)}} \\
Agency & Explanation & 0.656 & 0.245 & .007 & .284 & ** \\
Transparency & Control & $-$0.334 & 0.267 & .211 & $-$.119 & \\
Satisfaction & Explanation & $-$0.352 & 0.205 & .086 & $-$.124 & . \\
Satisfaction & Transparency & 0.702 & 0.091 & $<$.001 & .698 & *** \\
\addlinespace
\multicolumn{7}{l}{\textit{Reading time $\geq$ 30\,s ($n = 171$)}} \\
Agency & Explanation & 0.399 & 0.192 & .038 & .182 & * \\
Transparency & Control & $-$0.516 & 0.217 & .017 & $-$.175 & * \\
Satisfaction & Explanation & $-$0.405 & 0.161 & .012 & $-$.139 & * \\
Satisfaction & Transparency & 0.707 & 0.081 & $<$.001 & .715 & *** \\
\addlinespace
\multicolumn{7}{l}{\textit{Reading time $\geq$ 60\,s ($n = 157$)}} \\
Agency & Explanation & 0.484 & 0.207 & .019 & .222 & * \\
Transparency & Control & $-$0.484 & 0.230 & .035 & $-$.175 & * \\
Satisfaction & Explanation & $-$0.463 & 0.176 & .009 & $-$.163 & ** \\
Satisfaction & Transparency & 0.714 & 0.087 & $<$.001 & .695 & *** \\
\addlinespace
\multicolumn{7}{l}{\textit{Reading time $\geq$ 90\,s ($n = 143$)}} \\
Agency & Explanation & 0.435 & 0.214 & .042 & .200 & * \\
Transparency & Control & $-$0.387 & 0.236 & .100 & $-$.145 & \\
Satisfaction & Explanation & $-$0.484 & 0.173 & .005 & $-$.173 & ** \\
Satisfaction & Transparency & 0.711 & 0.091 & $<$.001 & .675 & *** \\
\bottomrule
\end{tabular}
\vspace{0.5em}
\begin{minipage}{0.95\linewidth}
\footnotesize
\textit{Note.} Estimator: WLSMV; same model specification as Table~\ref{tab:app-sem-paths}, of which only four key paths are shown. $\beta$ = standardized coefficient (std.all). The task-time sample excludes participants below the 25th percentile of task time (188\,s); the reading-time samples require at least the stated total article reading time. $^{.}p<.10$. $^{*}p<.05$. $^{**}p<.01$. $^{***}p<.001$.
\end{minipage}
\end{table}

\begin{table}[!htbp]
\centering
\caption{Task time and total reading time (seconds) by condition, analytic sample ($N = 180$).}
\label{tab:app-time-by-condition}
\small
\begin{tabular}{lcccccc}
\toprule
 & \multicolumn{3}{c}{Task time} & \multicolumn{3}{c}{Reading time} \\
\cmidrule(lr){2-4}\cmidrule(lr){5-7}
Condition & $M$ & Mdn & $SD$ & $M$ & Mdn & $SD$ \\
\midrule
Baseline ($n = 43$) & 306.4 & 236.0 & 174.1 & 213.9 & 163.0 & 168.9 \\
Explanation ($n = 51$) & 267.1 & 236.0 & 106.1 & 164.4 & 146.0 & 101.4 \\
Control ($n = 42$) & 336.7 & 314.0 & 156.9 & 228.2 & 199.5 & 152.7 \\
Explanation + Control ($n = 44$) & 279.6 & 245.0 & 108.1 & 171.6 & 151.5 & 120.0 \\
\bottomrule
\end{tabular}
\vspace{0.5em}
\begin{minipage}{0.95\linewidth}
\footnotesize
\textit{Note.} Tests of whether time differed by condition: 2$\times$2 ANOVAs (Explanation $\times$ Control) on log-transformed time, and Kruskal--Wallis tests across the four conditions. \textit{Task time:} Explanation $p = .051$, Control $p = .195$, interaction $p = .497$; Kruskal--Wallis $p = .216$. \textit{Reading time:} Explanation $p = .091$, Control $p = .723$, interaction $p = .394$; Kruskal--Wallis $p = .161$. No test is significant at $p < .05$.
\end{minipage}
\end{table}

\begin{table*}[!htbp]
\centering
\caption{Ratings (item means, 1--7) by task-time group, analytic sample. Groups are formed by a median split on task time: lower = at or below the median (246\,s, $n = 90$), higher = above the median ($n = 90$). $d$ = higher minus lower. Last two columns: $p$ for the group $\times$ Explanation and group $\times$ Control interactions.}
\label{tab:app-time-ratings}
\small
\begin{tabular}{lccccccc}
\toprule
Rating & $M$ lower & $M$ higher & $d$ & $p$ (group) & $p$ (group $\times$ Expl.) & $p$ (group $\times$ Contr.) \\
\midrule
Trust & 4.42 & 4.49 & 0.05 & .524 & .182 & .927 \\
Satisfaction & 4.91 & 4.99 & 0.06 & .604 & .212 & .454 \\
Transparency & 5.14 & 5.21 & 0.06 & .388 & .641 & .209 \\
Agency & 4.74 & 4.46 & $-$0.22 & .152 & .973 & .586 \\
\bottomrule
\end{tabular}
\end{table*}

\begin{table}[!htbp]
\centering
\caption{Behavior by task-time group. Groups are formed by a median split on task time (lower = at or below 246\,s, higher = above). $M$ and Mdn are the mean and median of the behavior within each group. Conditions in which the behavior is possible only. Wilcoxon tests.}
\label{tab:app-time-behavior}
\small
\begin{tabular}{lccccc}
\toprule
Behavior & $n$ lower/higher & $M$ lower & $M$ higher & Mdn (l/h) & $p$ \\
\midrule
Article clicks & 90/90 & 5.28 & 3.57 & 4.0/3.0 & $<$.001 \\
Feed refreshes & 90/90 & 0.69 & 0.07 & 0.0/0.0 & $<$.001 \\
Explanation views (explanation conditions) & 50/45 & 2.18 & 2.18 & 1.0/2.0 & .405 \\
History removals (control conditions) & 38/48 & 0.95 & 0.17 & 0.0/0.0 & .056 \\
Reading time (s) & 90/90 & 110.6 & 275.1 & 114.0/250.5 & $<$.001 \\
\bottomrule
\end{tabular}
\vspace{0.5em}
\begin{minipage}{0.95\linewidth}
\footnotesize
\textit{Note.} Percentages are the shares of participants who performed the behavior at least once, lower vs.\ higher task-time group (Fisher's exact tests). Opened an explanation (explanation conditions): 76.0\% vs.\ 82.2\% ($p = .615$). Removed a history item (control conditions): 28.9\% vs.\ 14.6\% ($p = .118$). Medians of 0 reflect that most participants did not perform the behavior; the Wilcoxon tests compare the full distributions, not only the medians.
\end{minipage}
\end{table}

\begin{table}[!htbp]
\centering
\caption{Continuous moderation by $z$-scored log task time (analytic sample, $N = 180$)}
\label{tab:app-time-moderation}
\small
\begin{tabular}{llcccc}
\toprule
Outcome & Term & $b$ & $SE$ & $p$ & $\beta$ \\
\midrule
Agency & Time & $-$0.011 & 0.102 & .914 & $-$.010 \\
 & Time $\times$ Explanation & 0.005 & 0.198 & .978 & .002 \\
 & Time $\times$ Control & $-$0.187 & 0.196 & .341 & $-$.083 \\
\addlinespace
Transparency & Time & 0.216 & 0.140 & .124 & .146 \\
 & Time $\times$ Explanation & $-$0.157 & 0.270 & .561 & $-$.053 \\
 & Time $\times$ Control & 0.187 & 0.249 & .452 & .063 \\
\addlinespace
Satisfaction & Time & 0.073 & 0.103 & .479 & .050 \\
 & Time $\times$ Explanation & $-$0.054 & 0.189 & .774 & $-$.019 \\
 & Time $\times$ Control & 0.047 & 0.152 & .756 & .016 \\
\bottomrule
\end{tabular}
\vspace{0.5em}
\begin{minipage}{0.95\linewidth}
\footnotesize
\textit{Note.} Estimator: WLSMV; same model specification as Table~\ref{tab:app-sem-paths}, with $z$-scored log task time and its interactions with Explanation and Control added as predictors of Agency, Transparency, and Satisfaction. $\beta$ = standardized coefficient (std.all). No term is significant at $p < .10$.
\end{minipage}
\end{table}

\clearpage
\subsection{Article Generation Prompt}
\label{SEC:GenerationPrompt}
The following system and user prompts were used to generate article text via the Claude 4.5 Haiku model (Anthropic). In the pilot study, this prompt generated the full text for every article, since no original article text was retrieved. In the main study (Section~\ref{section:main_design}), the identical prompt was used only as a fallback, generating full text for the 546 articles (6.9\% of the final pool) for which the original published text could not be retrieved.

\paragraph{System prompt.}
\begin{quote}
\ttfamily
You are a staff writer at a major online news outlet. Write in plain text only. No markdown, no headers, no bold, no italics, no formatting of any kind. Just clean paragraphs.
\end{quote}

\paragraph{User prompt.}
\begin{quote}
\ttfamily
You are a staff writer at a major online news outlet. Your editor has given you a headline and summary --- expand it into a publishable article.

Title: \{title\}\\
Category: \{category\}\\
Summary: \{abstract\}

Writing guidelines:
\begin{itemize}
\item Length: 150-300 words depending on the story. Breaking news is shorter. Features and analysis run longer.
\item Structure: vary it. Lead with the most important fact, a scene, a statistic, or a question --- whichever fits the story best.
\item Paragraphs: 2 to 4. Not every story needs the same shape.
\item Tone: match the category. Sports can be energetic. Finance should be measured. Health should be clear and calm. News should be direct.
\item Do not repeat the title word-for-word in the opening sentence.
\item Do not invent quotes, names, numbers, or details not in the summary.
\item Do not include a headline, byline, date, or section label.
\item Write in third person.
\item End naturally --- not every article needs a forward-looking conclusion. Sometimes the story just ends.
\end{itemize}
\end{quote}
\{title\}, \{category\}, and \{abstract\} were populated per-article with the corresponding MIND dataset title, category, and abstract fields at generation time.

\end{document}